\documentclass[11pt,a4paper]{article}
\usepackage[margin=2.25cm]{geometry}
\usepackage{amsmath,amssymb,bm}
\usepackage{graphicx,float}
\usepackage{booktabs}
\usepackage{xcolor}
\usepackage{hyperref}
\usepackage{authblk}
\definecolor{hempink}{HTML}{C21875}

\usepackage{hyperref}
\usepackage{authblk}
\usepackage[normalem]{ulem}

\hypersetup{colorlinks=true,linkcolor=black,citecolor=black,urlcolor=black}

\renewcommand{\floatpagefraction}{0.55}

\newcommand{\dd}{\mathrm d}
\newcommand{\ii}{\mathrm i}
\newcommand{\CS}{N_{\mathrm{CS}}}
\newcommand{\mf}{\widetilde m_f}
\newcommand{\om}{\widetilde\omega}

\newcommand{\e}{\mathrm e}
\newcommand{\R}{\mathcal R}
\newcommand{\C}{\mathcal C}

\title{Fermionic Backreaction on Gravitating Electroweak Sphalerons}
\author[1]{Hendrik Mennenga\thanks{\href{mailto:handrik.mennenga@uni-oldenburg.de}{hendrik.mennenga@uni-oldenburg.de}}}
\author[1]{Jutta Kunz\thanks{\href{mailto:jutta.kunz@uni-oldenburg.de}{jutta.kunz@uni-oldenburg.de}}}
\author[2]{Yakov Shnir\thanks{\href{mailto:shnir@theor.jinr.ru}{shnir@theor.jinr.ru}}}

\affil[1]{Institute of Physics, Carl von Ossietzky University, Oldenburg D-26111, Germany}
\affil[2]{BLTP, JINR, Dubna 141980, Moscow Region, Russia}

\date{\today}

\begin{document}
\maketitle

\begin{abstract}
We investigate self-consistent fermionic bound states in gravitating electroweak sphaleron backgrounds within the Einstein–SU(2) Yang–Mills–Higgs system, including the backreaction of an occupied fermionic bound state
with $N_F=1$ or $3$.
We construct the sphaleron barrier at fixed Chern–Simons number and study the associated fermionic spectral flow.
While weak Yukawa coupling only moderately deforms the barrier, sufficiently heavy fermions change its structure qualitatively and lead to additional stationary solutions.
For some of these solution families, the occupied fermion level approaches the negative continuum at both ends of the constrained path.
Variation of the gravitational coupling gives two sphaleron branches. On the excited branch (e), the rescaled bosonic core approaches the fundamental Bartnik--McKinnon solution
when the electroweak scale becomes negligible compared
with the Planck scale, while
on the regular branch (r) the solutions reach the flat space limit.
In the test-field limit, we also recover the known normalizable fermionic zero mode on the Bartnik–McKinnon background.
At strong Yukawa coupling, the excited branch appears to approach a limiting configuration with a central curvature singularity.
Within the mean-field approximation, strong fermionic backreaction also produces regions of negative energy density and regular solutions with zero or negative ADM energy.
\end{abstract}

\section{Introduction}

The interaction between localized fermionic states and solitonic configurations has been studied in a variety of field-theoretic systems, where fermions can both probe and modify the structure of the underlying soliton.
In particular, topological arguments and index theorems relate the topology of suitable soliton backgrounds to the existence and number of fermionic zero modes \cite{Jackiw:1975fn, Callias:1977kg}.
Early studies focused primarily on fermions as probes of prescribed soliton backgrounds \cite{Hiller:1986ry}, as well as on fermion-induced quantum corrections to soliton energies and stability \cite{Farhi:2000ws}.
More recently, self-consistent treatments have shown that occupied massive fermionic bound states can back-react on the bosonic configurations and, in some systems, substantially deform their profile
\cite{Gani:2010pv,Klimashonok:2019iya,Perapechka:2018yux,Amari:2026qnt,Sawado:2026xyo,Dzhunushaliev:2025fat}.

Electroweak sphalerons are unstable, finite-energy saddle-point solutions that separate topologically distinct vacua of the electroweak theory \cite{Manton:1983nd,Klinkhamer:1984di}.
The anomalous nonconservation of fermion number in chiral gauge theories provides the quantum-field-theoretic link to this topology \cite{tHooft:1976rip}.
At finite temperature, transitions across the sphaleron barrier provide a mechanism for anomalous baryon- and lepton-number violation in the early Universe \cite{Kuzmin:1985mm,Arnold:1987mh,Rubakov:1996vz}.
Fermionic zero modes in related $SU(2)$ field configurations have a long history.
In an extended-hadron model, Nohl obtained a normalizable fermion bound state at zero energy \cite{Nohl:1975jg}.
The relation of these configurations to sphalerons and fermion-number fractionalization was subsequently discussed by Boguta and Kunz \cite{Boguta:1985ut}.
In the electroweak theory, fermionic bound states and their spectral flow along the sphaleron barrier were studied in Refs.~\cite{Kunz:1993ir,Nolte:1993jt,Kunz:1994ah}.
A normalizable zero-energy mode in the electroweak sphaleron background was exhibited explicitly by Ringwald \cite{Ringwald:1988yt}.
The relation between sphalerons, spectral flow, and anomalies was subsequently reviewed in Ref.~\cite{Klinkhamer:2003hz}.

An additional motivation for studying fermions in sphaleron backgrounds is the possibility that fermion binding may modify the instability of the bosonic sphaleron.
A sufficiently strong dependence of the bound-state energy on the unstable bosonic mode could, in principle, turn the sphaleron into a local minimum of the total energy in a sector of fixed fermion number.
Related stabilization mechanisms due to bound states have been discussed for unstable electroweak configurations and were suggested also for the sphaleron \cite{Vachaspati:1992fi}.
The existence of a fermionic bound state by itself, however, is not sufficient to establish such a stabilization.
Fermionic effects on the stability of other unstable electroweak configurations, in particular electroweak strings, have also been investigated \cite{Earnshaw:1994jj,Naculich:1995cb}.

Quantum fermionic effects constitute a separate issue from the occupied-valence approximation considered here.
In particular, the fermion sea along the sphaleron barrier has been studied explicitly, including its contribution to the quantum-corrected barrier energy \cite{Diakonov:1993ru}.

Static minimum-energy paths in the spherical, zero-mixing-angle theory were constructed by Akiba, Kikuchi and Yanagida and have recently been revisited using current values of the electroweak parameters \cite{Akiba:1988ay,Matchev:2025ivr}.
The electroweak sphaleron has also been constructed at the physical weak mixing angle, where spherical symmetry is reduced to axial symmetry while the total energy remains close to that of the spherical approximation \cite{Kleihaus:1991ks,Kunz:1992uh}.

Gravitating electroweak sphalerons and bisphalerons have been studied in the purely bosonic system \cite{Greene:1992fw,Brihaye:2000ec}.
The Bartnik--McKinnon solutions themselves admit an interpretation as sphalerons of Einstein--Yang--Mills theory \cite{Galtsov:1991du}, and the broader class of gravitating non-Abelian solitons and black holes is reviewed in Ref.~\cite{Volkov:1998cc}.
Regular particlelike solutions of the self-consistent Einstein--Dirac system provide a further example of localized fermionic configurations coupled to gravity \cite{Finster:1998ws,Dolan:2015eua,Herdeiro:2017fhv,Herdeiro:2019mbz,Iwasawa:2025owk,Mizutani:2026vlc}. An investigation of spherically symmetric localized configurations of the Einstein–Dirac–Higgs system was recently carried out in \cite{Leith:2022icf}.
Studies of self-gravitating Skyrmions with localized fermions reveal a rich nonlinear structure, including multiple branches, strong deformations of the matter and metric fields, and violations of the usual energy conditions \cite{Dzhunushaliev:2024iag,Dzhunushaliev:2024kti}.
This motivates a corresponding analysis for gravitating electroweak sphalerons.

Here we consider the Einstein--$SU(2)$ Yang--Mills--Higgs system coupled to a chiral fermion doublet in the limit of vanishing weak mixing angle, $g'=0$.
The metric, gauge and Higgs fields, and the occupied fermion mode are solved simultaneously.
We address three connected questions: how the occupied level changes the sphaleron barrier,
how the fermionic bound states and the sphaleron solutions change with increasing Yukawa coupling,
and how those families are affected by the gravitational coupling.
The numerical results are then used to identify the approach of the rescaled bosonic core on the excited branch to the Bartnik--McKinnon solution~\cite{Bartnik:1988am}, evidence for a singular limiting configuration at large $y_f$, and regions of negative energy density as well as regular solutions with zero or negative ADM energy.

\section{Model and radial reduction}

This section first specifies the four-dimensional theory and its conventions, and then introduces the spherically symmetric reduction used throughout the paper.  
Hypercharge is neglected, $g'=0$ (equivalently $\theta_W=0$), so that the Einstein--$SU(2)$ Yang--Mills--Higgs system with one chiral fermion doublet admits a spherical truncation \cite{Klinkhamer:1984di,Kunz:1993ir}.

\subsection{Four-dimensional theory and conventions}

The four-dimensional action is
\begin{align}
S=\int \dd^4x\sqrt{-g}\Bigg[
&\frac{R}{16\pi G}
-\frac14 W^a_{\mu\nu}W^{a\mu\nu}
-(D_\mu\Phi)^\dagger D^\mu\Phi
-\lambda\left(\Phi^\dagger\Phi-\frac{v^2}{2}\right)^2
\notag\\
&+\frac{1}{2}
 \bar q_L\gamma^\mu
 \overleftrightarrow{\mathcal D_\mu}q_L
+\frac{1}{2}
 \bar q_R\gamma^\mu
 \overleftrightarrow{\nabla_\mu}q_R
-y_f\left(
\bar q_L\mathcal H q_R
+\bar q_R\mathcal H^\dagger q_L
\right)
\Bigg].
\label{eq:action}
\end{align}
Here $g_{\mu\nu}$ is the spacetime metric, $g=\det(g_{\mu\nu})$, $R$ is the Ricci scalar, and $G$ is Newton's constant, $g_{\rm YM}$ is the $SU(2)$ gauge coupling, $\lambda$ the Higgs self-coupling, $v$ the Higgs vacuum expectation value, and $\tau^a$ are the Pauli matrices. 
Greek indices $\mu,\nu=0,1,2,3$ label spacetime components, whereas $a,b,c=1,2,3$ label $SU(2)$ gauge components.
The $SU(2)$ field strength is
\begin{equation}
W^a_{\mu\nu}=\partial_\mu W^a_\nu-\partial_\nu W^a_\mu
+g_{\mathrm{YM}}\epsilon^{abc}W^b_\mu W^c_\nu,
\end{equation}
and the gauge-covariant derivative of the Higgs doublet is
\begin{equation}
D_\mu\Phi=\left(\partial_\mu-\frac{\ii g_{\mathrm{YM}}}{2}\tau^aW^a_\mu\right)\Phi.
\end{equation}
The left-handed fields form the gauge doublet
\begin{equation}
q_L=\begin{pmatrix}u_L\\ d_L\end{pmatrix}
\end{equation}
whereas the gauge-singlet right-handed fields are collected into the
custodial doublet
\begin{equation}
q_R=\begin{pmatrix}u_R\\ d_R\end{pmatrix}.
\end{equation}

We use the mostly-plus metric convention
\begin{equation}
\eta_{\hat a\hat b}=\operatorname{diag}(-1,1,1,1),
\qquad
\{\gamma^{\hat a},\gamma^{\hat b}\}=2\eta^{\hat a\hat b},
\end{equation}
with
\begin{equation}
(\gamma^{\hat 0})^\dagger=-\gamma^{\hat 0},
\qquad
(\gamma^{\hat i})^\dagger=\gamma^{\hat i}.
\end{equation}
The curved-space Dirac matrices are
\begin{equation}
\gamma^\mu=e^\mu{}_{\hat a}\gamma^{\hat a},
\qquad
\{\gamma^\mu,\gamma^\nu\}=2g^{\mu\nu},
\end{equation}
and the Dirac adjoint is defined by
\begin{equation}
\bar q=-\ii q^\dagger\gamma^{\hat 0}.
\end{equation}

The spinor connection and the gravitationally covariant derivative are
\begin{equation}
\label{derv}
\nabla_\mu q=(\partial_\mu+\Omega_\mu)q,
\qquad
\Omega_\mu=\frac14\omega_{\mu\hat a\hat b}\gamma^{\hat a}\gamma^{\hat b}
=\frac18\omega_{\mu\hat a\hat b}[\gamma^{\hat a},\gamma^{\hat b}],
\end{equation}
The gauge-covariant derivative acts only on the left-handed doublet,
\begin{equation}
\mathcal D_\mu q_L=\left(\partial_\mu+\Omega_\mu
-\frac{\ii g_{\mathrm{YM}}}{2}\tau^aW^a_\mu\right)q_L,
\qquad
\nabla_\mu q_R=(\partial_\mu+\Omega_\mu)q_R.
\end{equation}
For the adjoint fields the corresponding derivatives read
\begin{align}
\nabla_\mu\bar q_R
&=\partial_\mu\bar q_R-\bar q_R\Omega_\mu,\\
\mathcal D_\mu\bar q_L
&=\partial_\mu\bar q_L-\bar q_L\Omega_\mu
+\frac{\ii g_{\mathrm{YM}}}{2}\bar q_L\tau^aW^a_\mu .
\end{align}
The bidirectional derivatives in Eq.~\eqref{eq:action} are defined by
\begin{align}
\bar q_L\gamma^\mu\overleftrightarrow{\mathcal D_\mu}q_L
&\equiv\bar q_L\gamma^\mu\mathcal D_\mu q_L
-(\mathcal D_\mu\bar q_L)\gamma^\mu q_L,\\
\bar q_R\gamma^\mu\overleftrightarrow{\nabla_\mu}q_R
&\equiv\bar q_R\gamma^\mu\nabla_\mu q_R
-(\nabla_\mu\bar q_R)\gamma^\mu q_R.
\end{align}
For the Yukawa interaction, the Higgs doublet is arranged into the $2\times2$ matrix
\begin{equation}
\mathcal H=(\widetilde\Phi,\Phi),
\qquad
\widetilde\Phi=\ii\tau_2\Phi^*.
\end{equation}
We impose degenerate Yukawa couplings,
\begin{equation}
 y_u=y_d\equiv y_f .
\end{equation}
At $g'=0$, the Higgs sector has a global $SU(2)_L\times SU(2)_R$ symmetry:
$SU(2)_L$ is gauged, while $SU(2)_R$ acts globally.  
The Higgs vacuum expectation value breaks this symmetry to the diagonal custodial $SU(2)$.
Equal Yukawa couplings preserve the custodial symmetry and allow the fermions to be organized in the grand-spin-zero Ansatz introduced below.

After spontaneous symmetry breaking, both fermions acquire the common mass
\begin{equation}
 m_f=\frac{y_f v}{\sqrt{2}} .
\end{equation}
A non-degenerate up--down mass splitting, $y_u\neq y_d$, breaks custodial symmetry and is incompatible with the spherical truncation adopted here \cite{Nolte:1995bd}.

\subsection{Dimensionless variables and spherical reduction}

We use the Schwarzschild-like metric convention standard in gravitating sphaleron studies \cite{Greene:1992fw,Brihaye:2000ec},
\begin{equation}
\dd s^2=-\sigma(x)^2N(x)\dd t^2+\frac{\dd r^2}{N(x)}+r^2\dd\Omega^2,
\qquad
N(x)=1-\frac{2\mu(x)}{x},
\label{eq:metric}
\end{equation}
where $x=M_Wr$ and $M_W=g_{\mathrm{YM}}v/2$.  
The dimensionless couplings and frequency are
\begin{equation}
\alpha=\sqrt{4\pi G}\,v,
\qquad
\epsilon=\frac{4\lambda}{g_{\mathrm{YM}}^2}=\frac{M_H^2}{2M_W^2},
\qquad
\mf=\frac{m_f}{M_W}=\frac{y_f v}{\sqrt2M_W},
\qquad
\om=\frac{\omega}{M_W}.
\label{eq:dimless}
\end{equation}
The physical scale is fixed by
\begin{equation}
 M_W=80.3625~\mathrm{GeV},\qquad
 M_H=125.13~\mathrm{GeV},\qquad
 v=246.2196719~\mathrm{GeV},
 \label{eq:physical-input}
\end{equation}
taken from current electroweak data \cite{ParticleDataGroup:2024cfk}.
Although the calculation is performed in the $g'=0$ truncation, these values set the physical scale and the remaining $SU(2)$--Higgs parameters.  
They give $g_{\mathrm{YM}}=0.65277075$ and $\epsilon=1.21223276$.

The parameters varied in our calculations are the Yukawa coupling $y_f$, the dimensionless parameter $\alpha$, and the occupation number $N_F$.
Since $v$ is kept fixed in these calculations, varying $\alpha$ corresponds to varying $G$.
However, the limit $\alpha\to 0$ can also be obtained by taking $v\to 0$ at fixed $G$.
The occupation number $N_F$ counts occupations
of the same degenerate radial level.
For $N_F=3$, the three occupied states are interpreted as the colour states of a quark doublet, with colour acting as a spectator degree of freedom.  
Because colour does not enter the grand spin $K=L+S+T$, all three states can occupy the same $K=0$ radial level.  
Their identical electroweak and gravitational contributions are represented by $N_F=3$; QCD interactions are not included.

The spherical truncation relies on both $g'=0$ and degenerate Yukawa couplings.  
At nonzero weak mixing angle, the electroweak sphaleron is only
axially symmetric \cite{Kleihaus:1991ks}.
In addition, we employ a mean-field approximation with occupied fermionic bound states.
The renormalized Dirac sea and vacuum polarization are not included.
Fermion-sea contributions along the sphaleron barrier were studied in Ref.~\cite{Diakonov:1993ru}; 
in a quantized treatment they are related to the spectral asymmetry of the Dirac Hamiltonian \cite{Niemi:1984vz}.

For the most general static, purely magnetic, spherically symmetric $SU(2)$ field we write
\begin{equation}
W_i^a=\frac{1}{g_{\mathrm{YM}}r}\left[(1-f_A)\epsilon_{aij}\hat r_j
+f_B(\delta_{ai}-\hat r_a\hat r_i)+f_C\hat r_a\hat r_i\right],
\end{equation}
while the Higgs doublet is
\begin{equation}
\Phi=\frac{v}{\sqrt2}\left(H+\ii K\,\bm\tau\cdot\hat{\bm r}\right)
\begin{pmatrix}0\\1\end{pmatrix}.
\end{equation}
A residual radial $U(1)$ gauge transformation acts on
$w=f_A+\ii f_B$ and $h=H+\ii K$.  We impose the radial gauge
\begin{equation}
f_C=0.
\label{eq:radialgauge}
\end{equation}
The fermion is restricted to the grand-spin-zero sector.  With the
spin--isospin singlet $\chi_h$, satisfying
$(\bm\sigma+\bm\tau)\chi_h=0$, the Ansatz is
\begin{align}
q_L&=M_W^{3/2}\e^{-\ii\omega t}
\left(G_L+\ii\bm\sigma\cdot\hat{\bm r}\,F_L\right)\chi_h,\\
q_R&=\ii M_W^{3/2}\e^{-\ii\omega t}
\left(G_R-\ii\bm\sigma\cdot\hat{\bm r}\,F_R\right)\chi_h.
\label{eq:fermionansatz}
\end{align}
The four real radial functions $F_L,F_R,G_L,G_R$ form a single bound
eigenstate and are normalized collectively.

\subsection{Reduced radial action and energy}

To display the reduced action compactly, we define
\begin{align}
U&=f_A'^2+f_B'^2+2x^2(H'^2+K'^2),\\
P&=\frac{(f_A^2+f_B^2-1)^2}{2x^2}
+(H^2+K^2)(1+f_A^2+f_B^2)+2f_A(K^2-H^2)-4f_BHK
+\epsilon x^2(H^2+K^2-1)^2,
\label{eq:UP}
\end{align}
where a prime denotes $\dd/\dd x$.
For the fermion sector, we define
\begin{align}
Q&=G_L^2+F_L^2+G_R^2+F_R^2,\\
A_Y&=G_RG_L-F_RF_L,\qquad B_Y=F_RG_L+F_LG_R,\\
D_F&=x^2\left(F_R'G_R-G_R'F_R+F_L'G_L-G_L'F_L\right),\\
A_F&=x\left[2F_RG_R+2f_AG_LF_L+f_B(G_L^2-F_L^2)\right],\\
Y_F&=2x^2\mf\left[H A_Y-K B_Y\right].
\end{align}
After integrating over the angular variables and introducing the
dimensionless time $\tau=M_Wt$, the stationary reduced action becomes
\begin{equation}
S_{\rm red}=\frac{4\pi}{g_{\mathrm{YM}}^2}\int\dd\tau\,\dd x
\left\{\sigma\left[\frac{4}{\alpha^2}\mu'-NU-P\right]-g_{\mathrm{YM}}^2\R_F\right\},
\label{eq:redaction}
\end{equation}
with
\begin{equation}
\R_F=\sigma\sqrt N\,D_F+\sigma A_F+\sigma Y_F
-\frac{\om x^2}{\sqrt N}Q.
\label{eq:fermionrouth}
\end{equation}
For $\alpha>0$, the on-shell ADM energy \cite{Arnowitt:1962hi} follows from
the asymptotic mass function,
\begin{equation}
E_{\rm ADM}=\frac{16\pi M_W}{\alpha^2g_{\mathrm{YM}}^2}\mu(\infty).
\label{eq:energy}
\end{equation}
Equivalently, it can be decomposed as
\begin{align}
E_{\rm ADM} &= E_{\rm bos}+E_{\rm val},\nonumber\\
E_{\rm bos} &= \frac{4\pi M_W}{g_{\mathrm{YM}}^2}\int_0^\infty \!\dd x\,(NU+P),\nonumber \\
E_{\rm val} &= 4\pi M_W\om\int_0^\infty \!\dd x\,\frac{x^2Q}{\sigma\sqrt N}.
\label{eq:yukawa-energy-decomp}
\end{align}
For solutions approaching a regular flat-space configuration as $\alpha\to0$, the integral representation in Eq.~\ref{eq:yukawa-energy-decomp} remains finite and yields their total energy.

\section{Field equations and boundary-value problem}

Varying the reduced action \eqref{eq:redaction} with respect to the metric, gauge, Higgs, and fermion functions yields a coupled system of ordinary differential equations.
We present the Einstein, gauge, Higgs, and fermion equations before specifying the constraint, boundary conditions, and normalization.

\subsection{Field equations}

The explicit coordinate components of the fields and their covariant derivatives are collected in Appendices~A and B.
Variation with respect to $\mu$ and $\sigma$ gives
\begin{align}
\mu'&=\frac{\alpha^2}{4}\left[NU+P+g_{\mathrm{YM}}^2\frac{\om x^2}{\sigma\sqrt N}Q\right],
\label{eq:mu}\\
\frac{\sigma'}{\sigma}&=\frac{\alpha^2}{4}\left[\frac{2U}{x}
+g_{\mathrm{YM}}^2\left(\mathcal D+\frac{\om xQ}{\sigma N^{3/2}}\right)\right],
\label{eq:sigma}
\end{align}
where the fermionic source entering the equation for $\sigma$ is
\begin{align}
\mathcal D={}&\frac{1}{N}\left[f_B(F_L^2-G_L^2)-2f_AF_LG_L-2F_RG_R\right]
+\frac{\om x}{\sigma N^{3/2}}Q\notag\\
&+\frac{2\mf x}{N}\left[H(F_LF_R-G_LG_R)+K(F_LG_R+F_RG_L)\right].
\label{eq:Dscript}
\end{align}
The gauge-field equations are
\begin{align}
(\sigma Nf_A')'={}&\sigma\left[f_A\left(\frac{f_A^2+f_B^2-1}{x^2}+H^2+K^2\right)+K^2-H^2\right]
+g_{\mathrm{YM}}^2\sigma xG_LF_L,
\label{eq:fA}\\
(\sigma Nf_B')'={}&\sigma\left[f_B\left(\frac{f_A^2+f_B^2-1}{x^2}+H^2+K^2\right)-2HK\right]
+\frac{g_{\mathrm{YM}}^2\sigma x}{2}(G_L^2-F_L^2),
\label{eq:fB}
\end{align}
The Higgs equations are
\begin{align}
(2\sigma Nx^2H')'={}&\sigma\left[H\big((1-f_A)^2+f_B^2\big)-2f_BK
+2\epsilon x^2(H^2+K^2-1)H\right]+g_{\mathrm{YM}}^2\sigma x^2\mf A_Y,
\label{eq:H}\\
(2\sigma Nx^2K')'={}&\sigma\left[K\big((1+f_A)^2+f_B^2\big)-2f_BH
+2\epsilon x^2(H^2+K^2-1)K\right]-g_{\mathrm{YM}}^2\sigma x^2\mf B_Y.
\label{eq:K}
\end{align}

For the fermion sector, define
\begin{equation}
\Gamma=\frac1x+\frac{\sigma'}{2\sigma}+\frac{N'}{4N},
\qquad
N'=-\frac{2\mu'}x+\frac{2\mu}{x^2}.
\end{equation}
The four radial Dirac equations are then
\begin{align}
F_L'={}&-\left(\Gamma+\frac{f_A}{x\sqrt N}\right)F_L
-\frac{f_B}{x\sqrt N}G_L+\frac{\om}{\sigma N}G_L
-\frac{\mf}{\sqrt N}(HG_R-KF_R),\\
G_L'={}&-\left(\Gamma-\frac{f_A}{x\sqrt N}\right)G_L
-\frac{f_B}{x\sqrt N}F_L-\frac{\om}{\sigma N}F_L
-\frac{\mf}{\sqrt N}(HF_R+KG_R),\\
F_R'={}&-\left(\Gamma+\frac{1}{x\sqrt N}\right)F_R
+\frac{\om}{\sigma N}G_R-\frac{\mf}{\sqrt N}(HG_L-KF_L),\\
G_R'={}&-\left(\Gamma-\frac{1}{x\sqrt N}\right)G_R
-\frac{\om}{\sigma N}F_R-\frac{\mf}{\sqrt N}(HF_L+KG_L),
\label{eq:dirac}
\end{align}
Although the radial gauge sets $f_C=0$, the field equation obtained by varying $f_C$ before imposing the gauge condition must still be satisfied. 
It takes the form
\begin{equation}
\C(x)=\frac{2N}{x}(f_Af_B'-f_Bf_A')+2Nx(HK'-KH')
-\frac{g_{\mathrm{YM}}^2\sqrt N\,x}{2}(G_L^2+F_L^2)=0.
\label{eq:constraint}
\end{equation}

\subsection{Boundary conditions}

Regularity at the origin imposes
\begin{align}
\mu(0) &= 0, &
f_A(0) &= 1, &
f_B(0) &= 0, \nonumber\\
H'(0) &= 0, &
K(0) &= 0, &
F_L(0) &= F_R(0) = 0.
\label{eq:bc_origin}
\end{align}
At spatial infinity, asymptotic flatness and normalizability of the fermionic bound state require
\begin{align}
\sigma(\infty) &= 1, &
f_A'(\infty) &= 0, &
f_B'(\infty) &= 0, \nonumber\\
H'(\infty) &= 0, &
K'(\infty) &= 0, &
G_L(\infty) &= G_R(\infty) = 0, \nonumber\\
F_L(\infty) &= F_R(\infty) = 0.
\label{eq:bc_infinity}
\end{align}
Finite energy additionally requires $|w|\to1$, $|h|\to1$, and $w\to h^2$.
Writing $w(\infty)=\exp(i\theta_\infty)$, one obtains
\begin{equation}
h(\infty)=\pm \exp(i\theta_\infty/2).
\end{equation}
The two signs are related by a residual discrete $SU(2)$ gauge transformation and hence describe the same physical asymptotic state.

The occupied fermion mode is normalized by
\begin{equation}
 \mathcal{N}\equiv
 4\pi\int_0^\infty dx\,
 \frac{x^2}{\sqrt{N}}\,Q(x)
 = N_F .
\end{equation}
In the standard radial-gauge convention
\cite{Manton:1983nd,Akiba:1988ay}, the Chern--Simons number is
\begin{equation}
\CS=\frac{1}{2\pi}\int_0^\infty\dd x\,(f_Bf_A'-f_Af_B')
+\frac{\theta_\infty}{2\pi}.
\label{eq:ncs}
\end{equation}
For the parity-symmetric bosonic sphaleron, $f_B=H=0$ and $\CS=1/2$.
When an occupied fermionic bound state is allowed to backreact on the gauge and Higgs fields, the equations for $f_B$ and $H$ get source terms from $(G_L^2-F_L^2)$ and $A_Y$, respectively.
In general, $f_B,H,F_L,F_R\neq0$, so neither $\CS=1/2$ nor $\omega=0$ is enforced.

\section{Numerical method and validation}

The coupled Einstein--Yang--Mills--Higgs--Dirac equations are solved as a
nonlinear two-point bound\-ary-value problem. After rewriting the second-order
bosonic equations as a first-order system, the fermion eigenvalue $\omega$ is
included as an additional unknown parameter. The normalization integral is
promoted to an auxiliary differential equation, so that the normalization
condition is imposed together with the regularity and asymptotic boundary
conditions. We use the residual-controlled
collocation algorithm \texttt{scipy.integrate.solve\_bvp} \cite{Virtanen:2020}.
The method approximates the radial functions by piecewise polynomials and adjusts them until the differential equations and boundary conditions are satisfied to the prescribed accuracy.
This algorithm constructs a continuously differentiable fourth-order collocation solution and refines the radial mesh where the local residual is largest.

To treat the infinite radial interval numerically, we introduce the compactified coordinate
\begin{equation}
 \rho=\frac{x}{x+L},
 \label{eq:radial-compactification}
\end{equation}
The origin is at $\rho=0$, and spatial infinity corresponds to $\rho\to1$.
We normally take $L=0.1$ using an endpoint-clustered initial mesh with
$900$--$1800$ points.
The mesh is subsequently refined adaptively and is allowed to contain up to $6\times10^4$ nodes.
The accepted collocation tolerance is typically between $1.5\times10^{-6}$ and $3\times10^{-6}$, selected final solutions are recomputed with tighter tolerances.
For diffuse states close to $|\omega|=m_f$ we change $L$, whereas for strongly localized and nearly singular configurations we introduce logarithmic coordinates $s=\ln x$.
The origin corresponds
to $s\to-\infty$, so the grid starts at a small positive radius
$x_{\min}$. There we impose the leading order of
Eq.~\eqref{eq:bc_origin}, with $H'=0$ enforced through
$z_H=2\sigma N x^2 H'=0$. This  Taylor expansion then gives an
initial guess when extending the grid inward.

A converged neighboring solution is used as the initial profile for the next value of $y_f$, $\alpha^2$, or $N_{\rm CS}$, and the parameter step is reduced automatically whenever the Newton correction fails.
When a solution branch turns back as a parameter is varied, that parameter can no longer be used to follow the branch continuously.
We therefore use secant predictors and pseudo-arclength continuation to follow the solutions through such turning points \cite{Keller1977}.

Several independent tests are applied to every accepted solution.
First, the ODE residuals are reevaluated on a dense uniform diagnostic grid, independently of the adaptive collocation mesh.
We record both the absolute residual and the scaled quantity
\begin{equation}
 {\cal R}_i^{\rm sc}(x)=
 \frac{|Y_i'(x)-F_i(x,Y)|}
 {1+|Y_i'(x)|+|F_i(x,Y)|}.
 \label{eq:scaled-numerical-residual}
\end{equation}
Here, $Y_i(x)$ denotes the $i$-th component of the first-order solution vector, while $F_i(x,Y)$ represents the corresponding right-hand side of the system.
For an exact solution satisfying $Y_i'=F_i(x,Y)$, the residual $\mathcal{R}_i^{sc}$ vanishes.
We also evaluate the boundary residuals and the radial-gauge constraint.
Second, the fermion number, $N_{\rm CS}$, and all energy integrals are recomputed by independent quadrature.
In the constrained calculation the prescribed and reconstructed Chern--Simons numbers must agree, and the numerical slope of the energy curve is checked against the envelope relation Eq.~\eqref{eq:envelope}.
Third, for $\alpha>0$ the ADM energy obtained from $\mu(\infty)$ (\ref{eq:energy}) is compared with the ADM energy computed
from the integrals in Eq.~(\ref{eq:yukawa-energy-decomp}).

As an indication of the numerical accuracy, the completed $N_F=1$ and $N_F=3$ barrier data sets used below contain $573$ accepted profiles.
The adaptive meshes contain between $9.2\times10^2$ and $5.0\times10^4$ nodes, with a median of $3.4\times10^3$.
The median maximum RMS collocation residual is $7.9\times10^{-7}$ and the largest accepted value is $2.0\times10^{-5}$ for configurations near the continuum.
The independently reconstructed fermion number differs from its target by a median of $5.6\times10^{-10}$ and by at most $6.3\times10^{-7}$.
The boundary and prescribed-$N_{\rm CS}$ residuals are typically at machine precision.
For the $424$ gravitating profiles the median relative difference between the two determinations of the ADM energy is $5.9\times10^{-10}$ and the largest is $1.5\times10^{-7}$.

\section{Results}
\renewcommand{\floatpagefraction}{0.85}

Here, we first discuss the two gravitational branches of the sphaleron solutions and the behavior of the excited branch in the limit $\alpha\to 0$.
We then investigate the regular branch, including the sphaleron barrier, the fermionic level crossings, and the appearance of additional stationary solutions. 
After comparing the stationary solutions on the two gravitational branches, we examine the properties of the excited branch in more detail.

\subsection{Gravitational branch structure and ADM energy}
\label{Grav-branches}

\begin{figure}[!htb]
\centering
\includegraphics[width=\textwidth]
{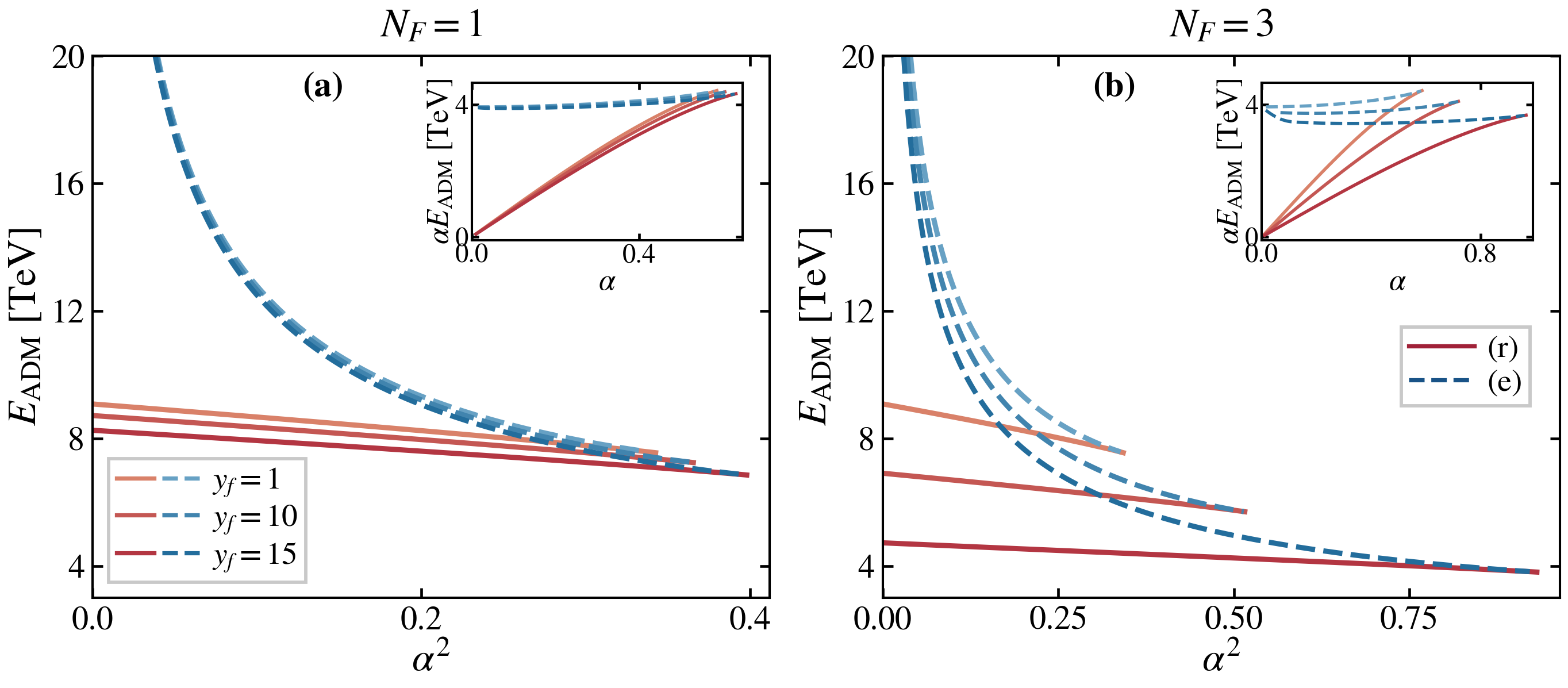}
\caption{ADM-energy branches for $y_f=1$, $10$, and $15$.
For both branches, the curves corresponding to $y_f=1,10,15$ are shown in progressively darker shades of red and blue, respectively.
Solid red curves show the regular branch (r), which connects to flat space. Dashed blue curves show the returning excited branch (e).
The main panels use a linear energy scale with an upper display limit of $20\,\mathrm{TeV}$.
The insets show the rescaled quantity $\alpha E_{\rm ADM}$.
For $N_F=3$ and $y_f=10$, the excited branch is shown down to the last converged point at $\alpha\simeq0.068$.
Panels (a) and (b) correspond to $N_F=1$ and $N_F=3$, respectively.}
\label{fig:adm-branches}
\end{figure}

For fixed fermion occupation $N_F$ and Yukawa coupling $y_f$, the sphaleron solutions connected to the flat-space sphaleron form two gravitational branches, as in the bosonic theory  \cite{Greene:1992fw,Brihaye:2000ec}.
We denote the branch that connects to the flat-space solution by $S_r$ (regular branch) and the returning branch by $S_e$ (excited branch).
This is seen in Fig.~\ref{fig:adm-branches} for $N_F=1$ and $N_F=3$ at $y_f=1$, $10$, and $15$.
The main panels display the ADM energy, while the insets show the rescaled combination $\alpha E_{\rm ADM}$.
At fixed $y_f$ and $N_F$, the two branches meet at a common turning point $\alpha_{\max}$. Table~\ref{tab:gravity-turning-points} lists selected turning points.

\begin{table}[!htb]
\centering
\caption{Gravitational turning points.
The large displacement at $N_F=3$, $y_f=15$ demonstrates
the strong occupation dependence in the heavy fermion regime.}
\vspace{0.2cm}
\label{tab:gravity-turning-points}
\begin{tabular}{c|c|cc}
\toprule
$N_F$ & $y_f$ & $\alpha_{\max}$ & $E_{\rm ADM}(\alpha_{\max})$ [TeV] \\
\midrule
$1$ & $0.05$ & $0.58498$ & $7.55620$ \\
$1$ & $1$    & $0.58527$ & $7.55395$ \\
$1$ & $15$   & $0.63098$ & $6.85530$ \\
\midrule
$3$ & $0.05$ & $0.58539$ & $7.55389$ \\
$3$ & $1$    & $0.58513$ & $7.55523$ \\
$3$ & $15$   & $0.96513$ & $3.81148$ \\
\bottomrule
\end{tabular}
\end{table}

On the regular branch (r), $E_{\rm ADM}$ tends to the finite energy of the corresponding flat-space solution as $\alpha\to0$. 
On the excited branch, the solutions do not approach a regular flat-space configuration as $\alpha\to0$.
Where $\alpha E_{\rm ADM}$ approaches a nonzero constant, the ADM energy diverges as $1/\alpha$. 
The limiting configuration of the excited branch as $\alpha\to 0$ is discussed in Sec.~5.1.1.
The agreement between the two independent determinations of the ADM energy, given by Eqs.~\eqref{eq:energy} and \eqref{eq:yukawa-energy-decomp},
provides an important consistency test for these branches.

\subsubsection{Bartnik--McKinnon limit and fermionic zero mode}
\label{sec:excited-weak-gravity}

We now consider $\alpha\to0$ at fixed $y_f$ on (e). 
In the fermion-free sector, the rescaled bosonic
configuration approaches
the fundamental Bartnik--McKinnon solution as $\alpha\to 0$ \cite{Bartnik:1988am,Brihaye:2000ec}.
The Bartnik--McKinnon configurations themselves admit the interpretation as sphalerons of Einstein--Yang--Mills theory \cite{Galtsov:1991du}.

The characteristic radius of the bosonic configuration on (e) contracts according to
\begin{equation}
 x_{\mathrm{core}}\propto\alpha .
\end{equation}
Consequently, the configuration is compressed into an arbitrarily small region around the origin when the limit $\alpha\rightarrow0$ is considered at fixed $x$.
A nontrivial limiting profile can therefore only be obtained after introducing the rescaled coordinate and mass function
\begin{equation}
 \widehat{x}=\frac{x}{\alpha},
 \qquad
 \widehat{\mu}(\widehat{x})=\frac{\mu(x)}{\alpha},
 \qquad
 N(\widehat{x})
 =1-\frac{2\widehat{\mu}(\widehat{x})}{\widehat{x}} .
 \label{eq:bm-rescaling-yukawa}
\end{equation}

The rescaled coordinate $\hat{x}$ is independent of the Higgs vacuum expectation value $v$.
In the fermion-free sector, the same limiting Einstein--Yang--Mills equations can therefore also be obtained by taking $v\to 0$ at fixed $G$. 
Gravity remains essential in this limit, since the Bartnik--McKinnon solution is an intrinsically self-gravitating configuration.

Keeping $\widehat{x}$ fixed while taking $\alpha\rightarrow0$ eliminates the Higgs-field contributions from the leading Yang--Mills and metric equations.
In the parity-symmetric fermion-free sector, $f_B=H=0$, the limiting equations become
\begin{align}
 \frac{\dd\widehat{\mu}}{\dd\widehat{x}}
 &=
 \frac{1}{4}\left[
 N\left(\frac{\dd f_A}{\dd\widehat{x}}\right)^2
 +\frac{(f_A^2-1)^2}{2\widehat{x}^{\,2}}
 \right],
 \label{eq:bm-mass-yukawa}
 \\
 \frac{1}{\sigma}\frac{\dd\sigma}{\dd\widehat{x}}
 &=
 \frac{1}{2\widehat{x}}
 \left(\frac{\dd f_A}{\dd\widehat{x}}\right)^2,
 \label{eq:bm-lapse-yukawa}
 \\
 \frac{\dd}{\dd\widehat{x}}
 \left(
 \sigma N\frac{\dd f_A}{\dd\widehat{x}}
 \right)
 &=
 \sigma\frac{f_A(f_A^2-1)}{\widehat{x}^{\,2}} .
 \label{eq:bm-gauge-yukawa}
\end{align}
Together with the regularity and asymptotic-flatness conditions
\begin{equation}
 \widehat{\mu}(0)=0,
 \qquad
 f_A(0)=1,
 \qquad
 \sigma(\infty)=1,
 \qquad
 f_A(\infty)=-1,
 \label{eq:bm-boundary-yukawa}
\end{equation}
these are the spherically symmetric $SU(2)$ Einstein--Yang--Mills equations yielding the fundamental Bartnik--McKinnon solution \cite{Bartnik:1988am}, which we denote by ${\rm BM}_1$.
This limiting behaviour is consistent with the known excited branch of the gravitating bosonic sphaleron \cite{Brihaye:2000ec}.

Comparing the fermion-free sphaleron at small $\alpha$ with an independent solution for $\mathrm{BM}_1$, we find that its gauge profile has one node, and that both the metric and rescaled mass function approach the corresponding $\mathrm{BM}_1$ profiles.

For $y_f\leq4$ on the $N_F=1$ returning branches, $\alpha E_{\rm ADM}$ approaches approximately $3.928~\mathrm{TeV}$ as $\alpha\to0$, in agreement with the independently computed ${\rm BM}_1$ solution.
For $y_f=15$, however, the fermion eigenvalue approaches the negative continuum, $\omega\to-m_f$, and the fermion becomes increasingly spread out.
Although the inner rescaled equations still approach the Bartnik--McKinnon system, the convergence of the normalized fermion state to the Bartnik--McKinnon zero mode will require a separate analysis of this extended tail.

The Bartnik--McKinnon background is known to support a normalizable zero-energy $s$-wave solution of the Dirac equation \cite{Gibbons:1993hg}.
Its relation to fermion-number nonconservation and level crossing in the Einstein--Yang--Mills sphaleron was studied in Refs.~\cite{Volkov:1993gp,Volkov:1994tp}.

For fixed $\alpha$, the fermion eigenvalue on the
excited branch approaches the positive continuum,
$\omega\to +m_f$, as $y_f$ decreases.
The normalized fermion mode becomes increasingly extended on the electroweak length scale and its local backreaction on the bosonic and metric fields disappears.
This behavior is compatible with a nontrivial fermionic Bartnik--McKinnon solution, since the relevant radial scale on the returning gravitational branch is $x\sim\alpha$.
In the test-field limit $N_F\to0$, the fermionic source terms in the bosonic equations vanish.
Taking subsequently $\alpha\to0$ at fixed $\hat x=x/\alpha$, the energy and Yukawa-mass terms in the rescaled Dirac equations are suppressed by $\alpha$, and the limiting fermion equation becomes the zero-energy massless Dirac equation on the Bartnik--McKinnon background.
Numerically, we recover the corresponding normalizable zero mode.

For fixed finite occupation $N_F$, however, the fermionic source terms need not vanish under the same rescaling.

\subsection{Regular branch (r)}
\label{sec:regular-branch}

\subsubsection{Constrained barriers and fermionic spectral flow}
\label{Barrier}

We first investigate the constrained energy curves associated with the regular sphaleron $S_r$ by varying $N_{\rm CS}$ at fixed $y_f$ and $\alpha^2$.
We then examine how these curves and the fermionic eigenvalues change with the Yukawa and gravitational couplings.

At each prescribed value $\nu$ of the Chern--Simons number, we extremize the ADM energy over all radial profiles while imposing the fermion normalization and the Chern--Simons constraint.  
This can be seen as the gravitating generalization of the constrained extremal-energy-path construction used for bosonic sphaleron barriers and sphaleron
barriers with fermionic backreaction
\cite{Akiba:1988ay,Nolte:1993jt,Matchev:2025ivr}. 
The word ``extremal'' is important here: 
the boundary-value problem determines a stationary configuration at fixed $\CS$, but it does not by itself prove that this configuration is the global minimum among all fields with the same $\CS$. 
We therefore refer to each continuous family of
such solutions as a constrained branch.

Accordingly, we introduce the constrained functional
\begin{equation}
\mathcal F_\nu
 =E_{\rm ADM}
 -\omega(\mathcal N-N_F)
 +\frac{8\pi^2M_W}{g_{\mathrm{YM}}^2}\,\xi\,(\CS-\nu).
\label{eq:constrained}
\end{equation}
The Lagrange multiplier $\xi$ modifies only the two Yang--Mills equations
in the bulk because $\CS$ is metric independent. Denoting the
right-hand sides of Eqs.~\eqref{eq:fA} and \eqref{eq:fB} by
$\mathcal E_A$ and $\mathcal E_B$, respectively, the constrained
equations are
\begin{align}
(\sigma N f_A')'
 &=\mathcal E_A-\xi f_B',
\\
(\sigma N f_B')'
 &=\mathcal E_B+\xi f_A'.
\label{eq:barriereq}
\end{align}
All remaining equations are solved
simultaneously. Along a differentiable constrained branch one has
\begin{equation}
\frac{\dd E_{\rm con}}{\dd\CS}
 =-\frac{8\pi^2M_W}{g_{\mathrm{YM}}^2}\,\xi ,
\label{eq:envelope}
\end{equation}
where $E_{\rm con}$ is the on-shell ADM energy on that branch.
Equation~\eqref{eq:envelope} provides an independent check of the
numerical continuation and gives $\xi$ a direct physical interpretation
as the generalized force conjugate to $\CS$.

A zero of $\xi$ has two related consequences.
First, the Chern--Simons constraint no longer contributes to the field equations, so that the original field equations at fixed fermion number are recovered.
Second, Eq.~\eqref{eq:envelope} implies that the energy is stationary along the constrained path.
Thus every zero of $\xi(N_{\rm CS})$ identifies a genuine stationary solution of the coupled system with $\mathcal N=N_F$, for which $N_{\rm CS}$ is determined dynamically.
Several zeros of $\xi$ therefore correspond to several stationary solutions of the coupled system at fixed fermion number.
On a vacuum-connecting branch, the local maximum of $E_{\rm con}$ that separates neighboring vacuum sectors is identified with the sphaleron.
Additional extrema generated by fermionic backreaction correspond to further stationary solutions.

When interpreting the fermion eigenvalues, one important point should be kept in mind.
A localized level exists only inside the mass gap, $|\omega|<m_f$. 
As $|\omega|\to m_f$, the fermionic bound state becomes increasingly extended, with its localization length diverging as the continuum is approached.
A branch of localized solutions may therefore terminate before the exact vacuum value $\CS=0$ or $1$ is reached, even though the bosonic part of the path has a regular vacuum limit. 
Such an endpoint signals the loss of fermion localization.

\paragraph{Vacuum-connecting sphaleron branch}

\begin{figure}[!t]
    \centering
    \includegraphics[width=\textwidth]
    {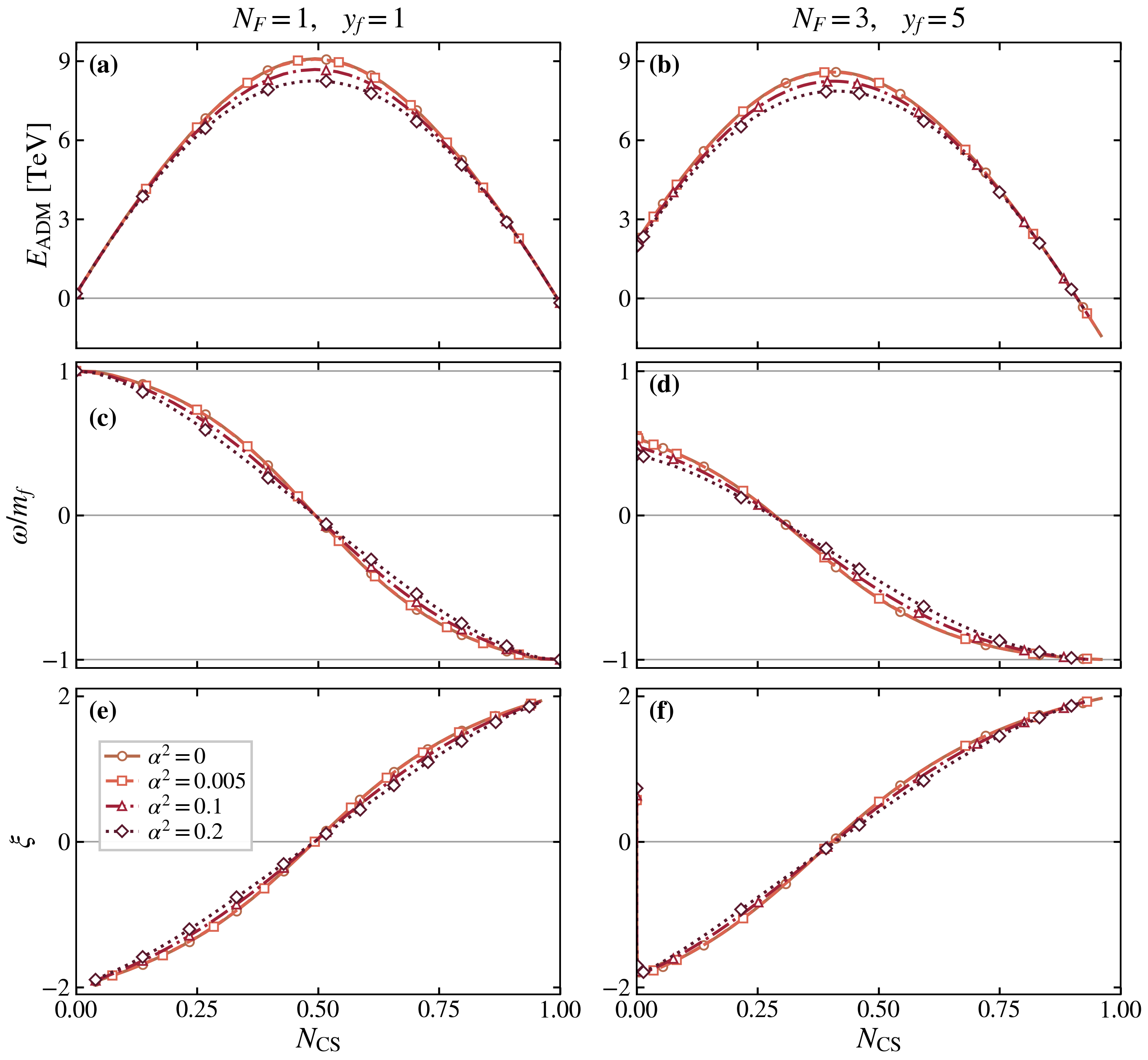}
    \caption{Vacuum-connecting sphaleron barriers and fermionic
    spectral flow. The left column, panels (a), (c), and (e), shows
    $N_F=1$, $y_f=1$; the right column, panels (b), (d), and (f), shows
    $N_F=3$, $y_f=5$. From top to bottom, the rows display
    $E_{\rm ADM}(N_{\rm CS})$, $\omega/m_f(N_{\rm CS})$, and
    $\xi(N_{\rm CS})$.}
    \label{fig:vacuum-sphaleron-comparison}
\end{figure}

In Fig.~\ref{fig:vacuum-sphaleron-comparison}, panels (a), (c), and (e), the energy forms a single smooth barrier between neighboring vacuum sectors.
Its maximum remains close to $\CS=1/2$, and the corresponding
$\xi$ curve has one zero in the same region. The agreement between the
maximum of $E_{\rm con}$ and the zero of $\xi$ is the direct numerical
realization of Eq.~\eqref{eq:envelope}.
Increasing $\alpha^2$ lowers the top of the barrier while leaving its overall shape unchanged.
This is the expected gravitational binding effect: the configuration at the top remains sphaleron-like, but its ADM energy is reduced by gravity.

Along this path, a level enters the mass gap from the positive continuum, crosses $\omega=0$, and approaches the negative continuum toward the neighboring vacuum sector.
The passage of the level through zero as $N_{\rm CS}$ changes is the standard spectral-flow phenomenon associated with the electroweak anomaly \cite{Niemi:1984vz,Kunz:1993ir,Kunz:1994ah}.
Backreaction changes the position and shape of the crossing but not its topological character.
Figure~\ref{fig:vacuum-sphaleron-comparison}, panels (b), (d), and (f) shows the corresponding results for $N_F=3$ and $y_f=5$.
The energy barrier remains smooth, but its maximum is shifted to smaller values of $N_{\rm CS}$.
The fermion eigenvalue likewise crosses zero, although the displayed branch starts with the level already inside the mass gap.
The corresponding zero of $\xi$ agrees with the position of the energy maximum.
The three occupied color states have identical eigenvalues, represented by a single curve, while their contributions to the fermionic source terms and the energy are multiplied by three.

The ADM-energy endpoints need not be equal.
Along the branch in Fig.~\ref{fig:vacuum-sphaleron-comparison}, panels (a), (c), and (e), we follow the same occupied fermion level, with $\omega\simeq +m_f$ at the beginning of the branch and $\omega\simeq -m_f$ at its end.
The bosonic vacua are gauge equivalent, but the total energies of the configurations differ because of their different fermionic contributions.
Along the constrained path, the barrier height relative to the initial configuration is given by the difference between the maximum energy and the initial energy.
In a fully quantum treatment, the assignment of fermion number and energy between the occupied level and the filled Dirac sea is modified, and the vacuum-polarization energy must also be included~\cite{Diakonov:1993ru}.
These effects are not included in the present mean-field approximation with occupied fermionic bound states.

\paragraph{Yukawa-coupling dependence of the constrained barrier}
\label{sec:barrier-yukawa-dependence}

\begin{figure}[!t]
    \centering
    \includegraphics[width=\textwidth]
    {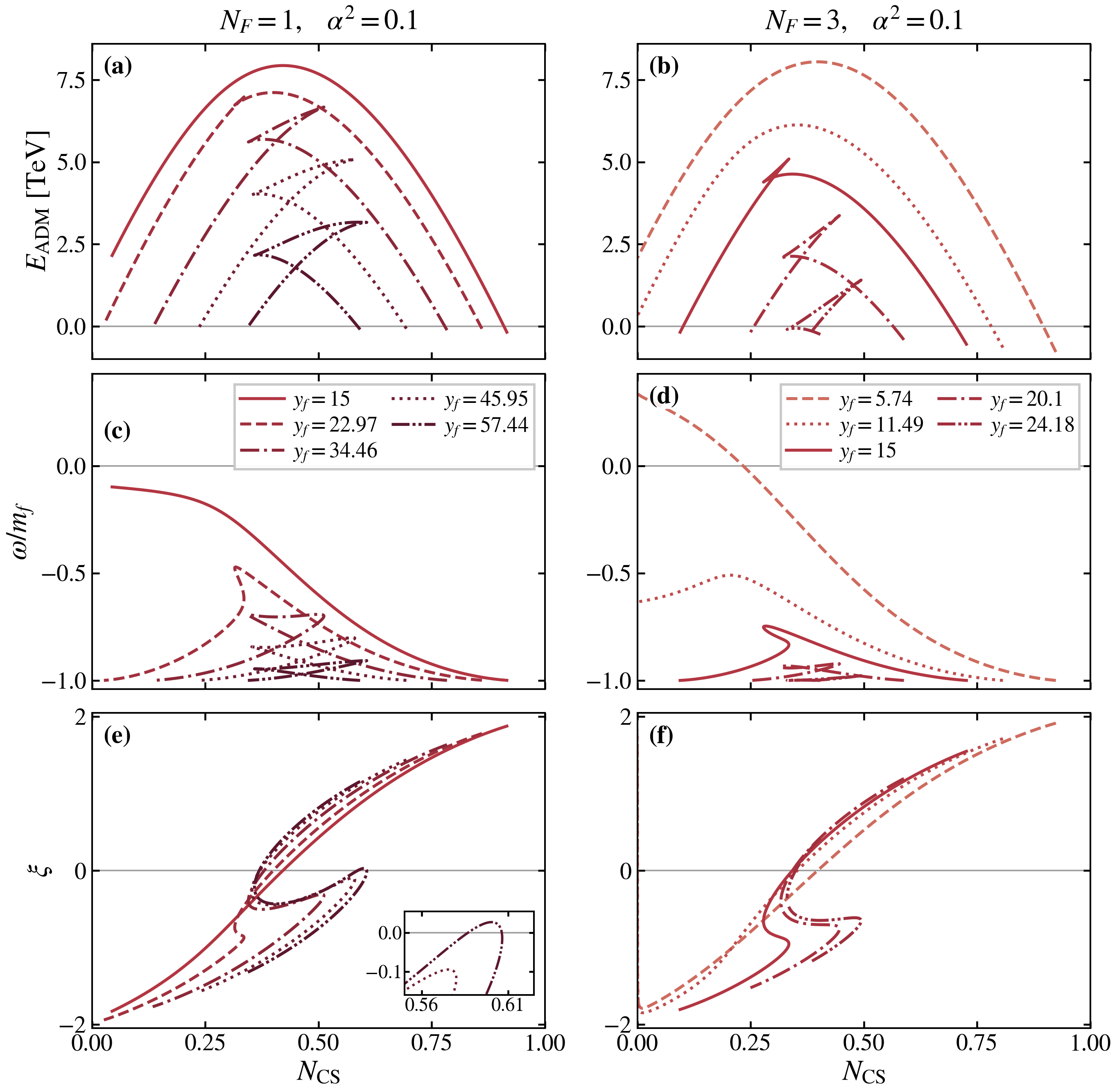}
    \caption{Dependence of the constrained barrier on the Yukawa coupling at $\alpha^2=0.1$. 
    From top to bottom, the rows show $E_{\rm ADM}(N_{\rm CS})$, the normalized occupied-state eigenvalue $\omega/m_f(N_{\rm CS})$, and the conjugate multiplier $\xi(N_{\rm CS})$ for $N_F=1$ (left) and $N_F=3$ (right).}
    \label{fig:yukawa-barrier}
\end{figure}

At fixed Higgs expectation value, $m_f=y_fv/\sqrt{2}$, so the deformation can be parameterized directly by the Yukawa coupling. 
To  isolate this effect from the gravitational deformation, we fix $\alpha^2=0.1$ and follow the same constrained solution family in $y_f$. 
Figure~\ref{fig:yukawa-barrier} compares the ADM energy, normalized eigenvalue and multiplier for $N_F=1$ and $N_F=3$.
Increasing $y_f$ lowers the barrier, shifts its stationary points and produces turning points in the projection onto $N_{\rm CS}$.

For $N_F=1$, the zero of $\xi$ corresponding to the regular sphaleron $S_r$, i.e., the principal zero, moves from $N_{\rm CS}=0.42145$ at $y_f=15$ to $N_{\rm CS}=0.36917$ at $y_f=57.44$. 
At $y_f=22.97$, $34.46$, and $45.95$ the constrained curve develops two turning points in $N_{\rm CS}$, but $\xi$ remains negative between them. 
Thus, only the stationary solution $S_r$ is found.
At $y_f=57.44$, the returning part of the curve crosses $\xi=0$ twice, giving rise to two additional stationary solutions. 
We denote them
by $A_r$ and $B_r$, in order of increasing $N_{\rm CS}$ at this reference coupling. 
For $\alpha^2=0.1$ their Chern--Simons numbers are $0.58657$ and $0.60633$, while $S_r$ lies at $0.36917$.
The middle-left panel shows that the occupied level remains negative for all Yukawa couplings shown and approaches the negative continuum as $y_f$ increases.

The corresponding $N_F=3$ solution behaves differently. 
At $y_f=5.74$ and $11.49$ a second zero occurs very close to $N_{\rm CS}=0$.
This solution is identified with a vacuum-sector non-topological soliton \cite{Nolte:1993jt}. 
Its occupied level approaches the negative continuum.  
From $y_f=15$ to $24.18$ the
constrained curves develop two turning points in $N_{\rm CS}$,
but $\xi$ remains negative along the part of the curve between these turning points.
Only the stationary solution corresponding to $S_r$
is found on these intervals.
Its normalized eigenvalue decreases to $\omega/m_f=-0.9988$ at $y_f=24.18$.
Following the solutions closer to the continuum, we find
$\omega/m_f=-0.99995$ already at $y_f\simeq24.41$.

On the followed $N_F=3$ family, localization is lost before we can determine whether $\xi$ reaches zero between the two turning points.
We therefore find no additional pair of stationary solutions analogous to $A_r$ and $B_r$ for $N_F=3$
within the calculated domain of normalizable solutions. 
This does not exclude disconnected $N_F=3$ families beyond the tracked branch.

The $N_F=1$, $y_f=57.44$ solution is consequently the first calculated case in which the strong Yukawa deformation produces two pronounced turning points in $N_{\rm CS}$ 
and an additional pair of stationary solutions of the original field equations.
We now examine this strong-coupling localized branch in more detail.

\paragraph{Strong Yukawa coupling}  

For sufficiently large fermion mass, fermionic backreaction changes the constrained energy curve qualitatively. 
Figure 4 illustrates this behavior for $N_F=1$ and $y_f=57.44$ at different values of $\alpha^2$. 
The curve develops two turning points in $N_{\rm CS}$, so that several distinct configurations can occur at the same Chern--Simons number. 
These configurations differ in their ADM energies and fermion eigenvalues. 
The occupied fermion level remains in the negative-energy part of the mass gap.

\begin{figure}[!ht]
    \centering
    \includegraphics[width=\textwidth]
    {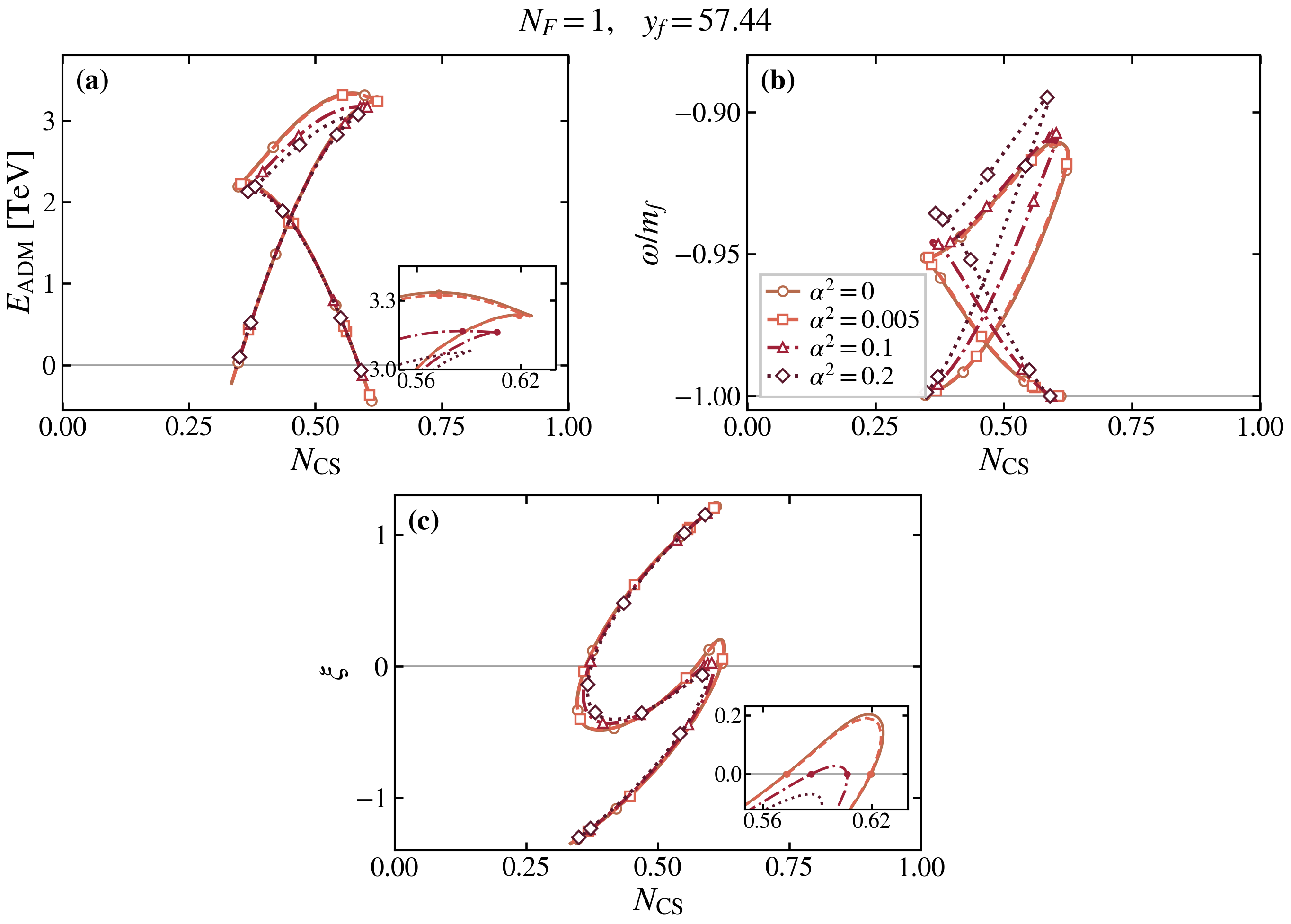}
    \caption{ADM energy (upper left), normalized occupied-state eigenvalue (upper right), and constraint multiplier (bottom) for
    $N_F=1$ and $y_f=57.44$. 
    The curves show $\alpha^2=0$, $0.005$, $0.1$, and $0.2$. From left to right in $N_{\rm CS}$ the stationary points are $S_r$, $A_r$, and $B_r$ whenever all three exist. }
    \label{fig:Nf1_heavy}
\end{figure}

With increasing $\alpha^2$, the ADM energy is lowered and the positions of the turning points shift, while the two turning points persist throughout the range shown in Fig.~\ref{fig:Nf1_heavy}.

The occupied eigenvalue remains negative.
It first emerges from the negative continuum, moves inside the mass gap, changes direction as the constrained curve passes through its two turning points,
and finally dives back into the negative continuum.
Thus the branch begins and ends at the negative continuum.
In particular, this family does not connect a positive-energy incoming state at $\omega=+m_f$ to a negative-energy outgoing state at $\omega=-m_f$.
It therefore no longer realizes the usual vacuum-to-vacuum spectral flow of the weak-coupling sphaleron barrier.

The stationary solution that evolves from the weak-coupling sphaleron is $S_r$. 
It moves close to the left turning point in Fig.~\ref{fig:Nf1_heavy} and persists for all the couplings shown.
On the same path, $A_r$ and $B_r$ lie near the right turning point for $\alpha^2=0$, $0.005$, and $0.1$. 
At $\alpha^2=0.2$, $\xi$ remains negative
between the two turning points.
Thus, the turning points in $N_{\rm CS}$ persist even though the additional stationary solutions $A_r$ and $B_r$ have disappeared.

For completeness, we also mention the presence of a further stationary solution in the vicinity of $N_{\rm CS}=0$, not shown here.
The flat-space limit of this solution corresponds to the strong-coupling solutions found in \cite{Nolte:1993jt}.
There it was already observed that sufficiently strong fermionic backreaction can deform the sphaleron barrier, generate additional stationary configurations, and produce paths which turn back and forth in $\CS$.
These solutions and their properties will be discussed elsewhere.

We end with a note of caution here.
The negative eigenvalues encountered for large fermion masses limit the physical interpretation of these classical branches.
In the present approximation {with fixed occupation numbers} the selected radial mode is treated as an explicit valence source even after it has entered the negative-energy part of the spectrum.
In a quantum description the same deformation changes the filled Dirac sea, and its vacuum-polarization energy must be included consistently \cite{Diakonov:1993ru}.
The localized heavy-fermion solutions are therefore well-defined stationary solutions of the truncated classical field equations, but their survival and stability in a renormalized many-body treatment cannot be inferred from the present calculation.

\subsubsection[\texorpdfstring{Yukawa dependence of $S_r$, $A_r$ and $B_r$}{Yukawa dependence of Sr, Ar and Br}]{Yukawa dependence of $S_r$, $A_r$ and $B_r$}
\label{sec:additional-strong-yukawa-branches}

\begin{figure}[H]
\centering
\includegraphics[width=\textwidth]{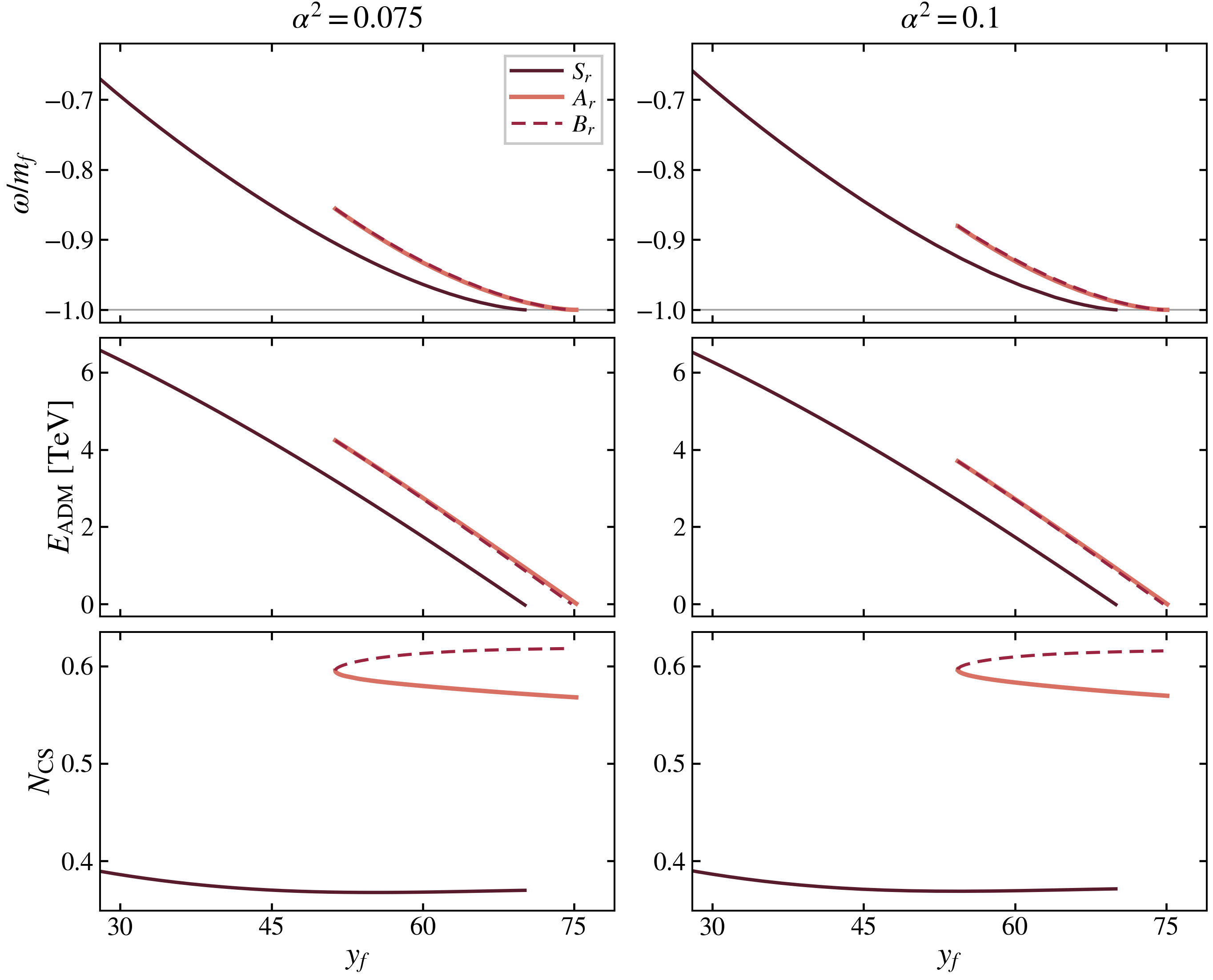}
\caption{Stationary solutions $S_r$, $A_r$ and $B_r$ on the regular branch at $N_F=1$. 
The left and right columns show $\alpha^2=0.075$ and $0.1$, respectively. 
From top to bottom the panels give $\omega/m_f$, $E_{\rm ADM}$ and $N_{\rm CS}$ as functions of $y_f$ in the heavy-fermion range.}
\label{fig:stationary-yukawa-r}
\end{figure}

Having identified $S_r$, $A_r$ and $B_r$ on the constrained path at a common $y_f$, we now set $\xi=0$ and follow each solution as $y_f$ varies. 
Figure~\ref{fig:stationary-yukawa-r} compares their normalized eigenvalues, ADM energies and Chern--Simons numbers. 

The additional stationary solutions $A_r$ and $B_r$ appear at higher Yukawa couplings as gravity increases. 
The pair appears at approximately $y_f=51.3$ for $\alpha^2=0.075$ and $y_f=54.3$ for $\alpha^2=0.1$.
At $y_f=57.44$, all three stationary solutions
therefore exist for both values of $\alpha^2$.
At $\alpha^2=0.1$ and $y_f=57.44$, $A_r$ and $B_r$ differ in ADM energy by only about $0.005\,\mathrm{TeV}$, while their separation in $N_{\rm CS}$ is about $0.020$.

Along $A_r$ and $B_r$ the occupied level approaches the negative continuum, $\omega/m_f=-1$, while the ADM energy decreases towards zero.
Additional stationary configurations have also been found on strongly deformed flat-space barriers \cite{Nolte:1993jt,Kunz:1994ah}.

\subsubsection[\texorpdfstring{Level crossing and energy balance of $S_r$}{Level crossing and energy balance of Sr}]{Level crossing and energy balance of $S_r$}
\label{sec:yukawa-continuation}

\begin{figure}[H]
\centering
\includegraphics[width=.79\textwidth]{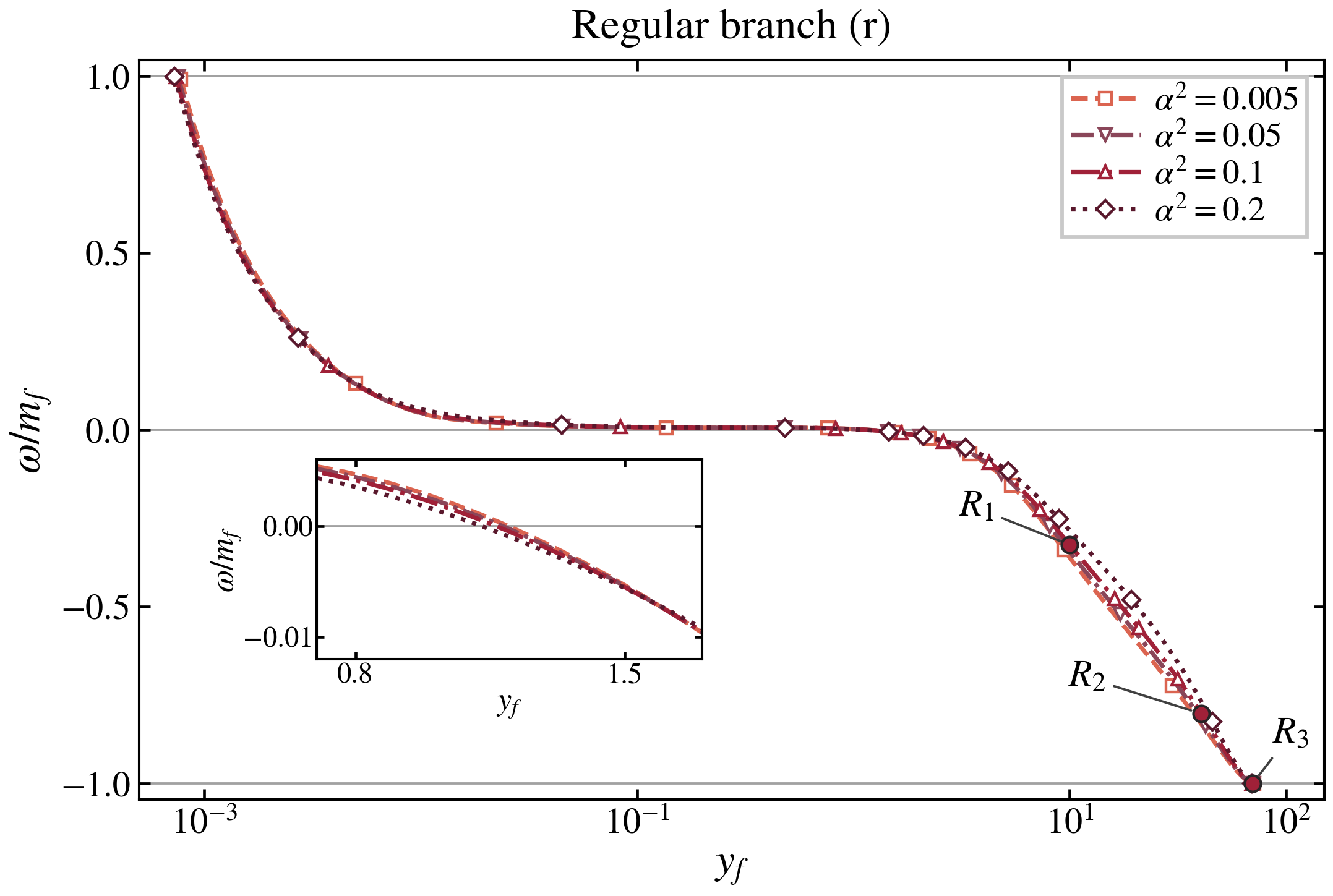}
\caption{Normalized eigenvalue $\omega/m_f$ of the sphaleron $S_r$ as a function of $y_f$ at fixed $\alpha^2$. 
The inset resolves the zero crossings. 
The points $R_i$ select the radial profiles in Fig.~\ref{fig:profileL}.}
\label{fig:yukawa-omega-r}
\end{figure}

Figure~\ref{fig:yukawa-omega-r} shows the dependence of the fermionic eigenvalue of the regular sphaleron $S_r$ on the Yukawa coupling, including its zero crossing.

Here the corresponding eigenvalues are depicted for $\alpha^2=0.005$, $0.05$, $0.1$, and $0.2$.
The lines $\omega/m_f=\pm1$ are the positive- and negative-energy continuum thresholds.
A localized mode requires $|\omega|<m_f$.
In the strict $y_f\to0$ limit, $m_f\to0$ and the mass gap closes.
Although $\omega/m_f\to+1$ in Fig.~\ref{fig:yukawa-omega-r}, the absolute eigenvalue also tends to zero, $\omega\to0$, together with the continuum threshold.
This limit should not be confused with the test-fermion zero mode of the bosonic sphaleron: here $N_F=1$ is kept fixed, and the fermionic source terms remain included in the coupled
field equations
as $y_f\to0$.

On the regular branch, the dependence of the
fermion eigenvalue on $y_f$
is only weakly affected by gravity.
The level leaves the positive continuum, crosses zero at $y_f\simeq1.1$--$1.2$, and approaches the negative continuum near $y_f\simeq70$.
Changing $\alpha^2$ shifts these values but does not alter their order.
This evolution resembles the familiar level crossing along a sphaleron barrier, but it is not itself a topological spectral-flow statement because the background and the Yukawa coupling are changed simultaneously.

Table \ref{tab:zero-crossings} summarizes the Yukawa couplings at which the fermion eigenvalues cross zero.
On (r), the value of $y_f$ at the zero crossing depends only weakly on $\alpha^2$.

\begin{figure}[H]
    \centering
    \includegraphics[width=\textwidth]
    {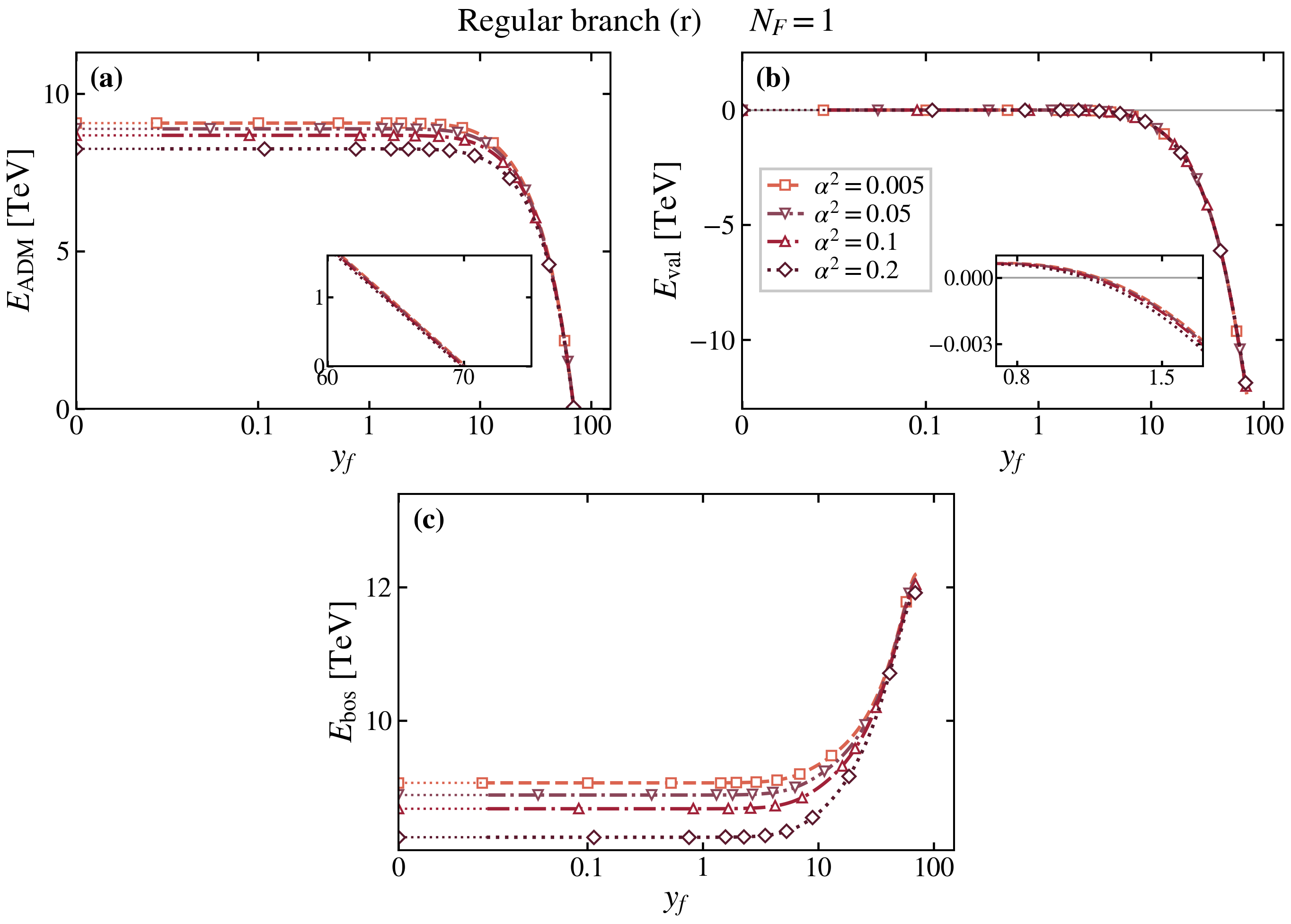}

    \caption{Bosonic and fermionic contributions to the ADM energy of $S_r$.
    Panels (a), (b), and (c) show the total ADM energy, the fermionic contribution, and the bosonic contribution, respectively, as functions of $y_f$ for $\alpha^2=0.005$, $0.05$, $0.1$, and $0.2$.}
    \label{fig:yukawa-energy-lower}
\end{figure}

We analyze the ADM energy using the bosonic and fermionic contributions in Eq.~\eqref{eq:yukawa-energy-decomp}.
For a normalized occupied level we may write
\begin{equation}
E_{\rm val}=N_F\omega\left\langle\frac1\sigma\right\rangle_F,
\qquad
\left\langle\frac1\sigma\right\rangle_F
=\frac{4\pi}{N_F}\int_0^\infty \!\dd x\,\frac{x^2Q}{\sqrt N}\frac1\sigma .
\label{eq:yukawa-redshift-average}
\end{equation}
Since $\langle1/\sigma\rangle_F>0$, the valence contribution changes sign with $\omega$.
On (r) $E_{\rm bos}$ varies comparatively slowly, whereas $E_{\rm val}$ becomes increasingly negative after the level crossing.
The two contributions nearly cancel as the fermion eigenvalue approaches the negative continuum.
The total ADM energy on (r) is shown down to $E_{\rm ADM}=0$ in Fig.~\ref{fig:yukawa-energy-lower}. 
Regular solutions with $E_{\rm ADM}<0$ also exist for slightly larger values of $y_f$.
The zero occurs close to $y_f\simeq70$ and depends only weakly on $\alpha^2$.
At $\alpha^2=0.1$, for example, the independently computed bosonic and valence contributions cancel at approximately $12.05\,\mathrm{TeV}$.
At $y_f=0$, the fermion mass gap closes.
Whether the self-consistent solutions approach a normalizable massless zero mode in this limit remains to be investigated.
The energy plots therefore use the independently computed bosonic sphaleron as the $y_f=0$ reference, with $E_{\rm val}=0$ and $E_{\rm ADM}=E_{\rm bos}$.

\subsubsection{Zero ADM energy and loss of localization}
\label{sec:regular-endpoints}

For $S_r$, the cancellation in Fig.~\ref{fig:yukawa-energy-lower} occurs while the occupied state is still localized. 
For $A_r$ and $B_r$ in Fig.~\ref{fig:stationary-yukawa-r}, the localization length grows as the energy falls. 
It therefore remains unclear whether either $A_r$ or $B_r$ reaches zero ADM energy while retaining a normalizable fermionic state.

The negative ADM energies found on (r) are mathematically consistent within the present fixed-occupation classical mean-field system.
They also have a close analogue in self-gravitating Skyrmion--fermion systems, where zero and negative ADM masses arise together with violations of the standard energy conditions \cite{Dzhunushaliev:2024iag,Dzhunushaliev:2024kti}.
In the present solutions the same mechanism is visible locally: 
the occupied negative level generates regions with negative energy density, so the energy conditions required by the standard positive-energy theorem are not satisfied \cite{Witten:1981mf,Kontou:2020bta}.
Thus, negative ADM energies are possible within our classical approximation, but their physical interpretation requires further investigation.
Once the level crosses zero, its particle--hole interpretation depends on the fermionic vacuum, and the renormalized Dirac-sea and vacuum-polarization energies omitted here can no longer be ignored \cite{Niemi:1984vz,Diakonov:1993ru}.

\subsection[Stationary points on the two constrained branches]{Stationary points on the two constrained branches}
\label{sec:barriers-r-e}

\begin{figure}[H]
\centering
\includegraphics[width=\textwidth]{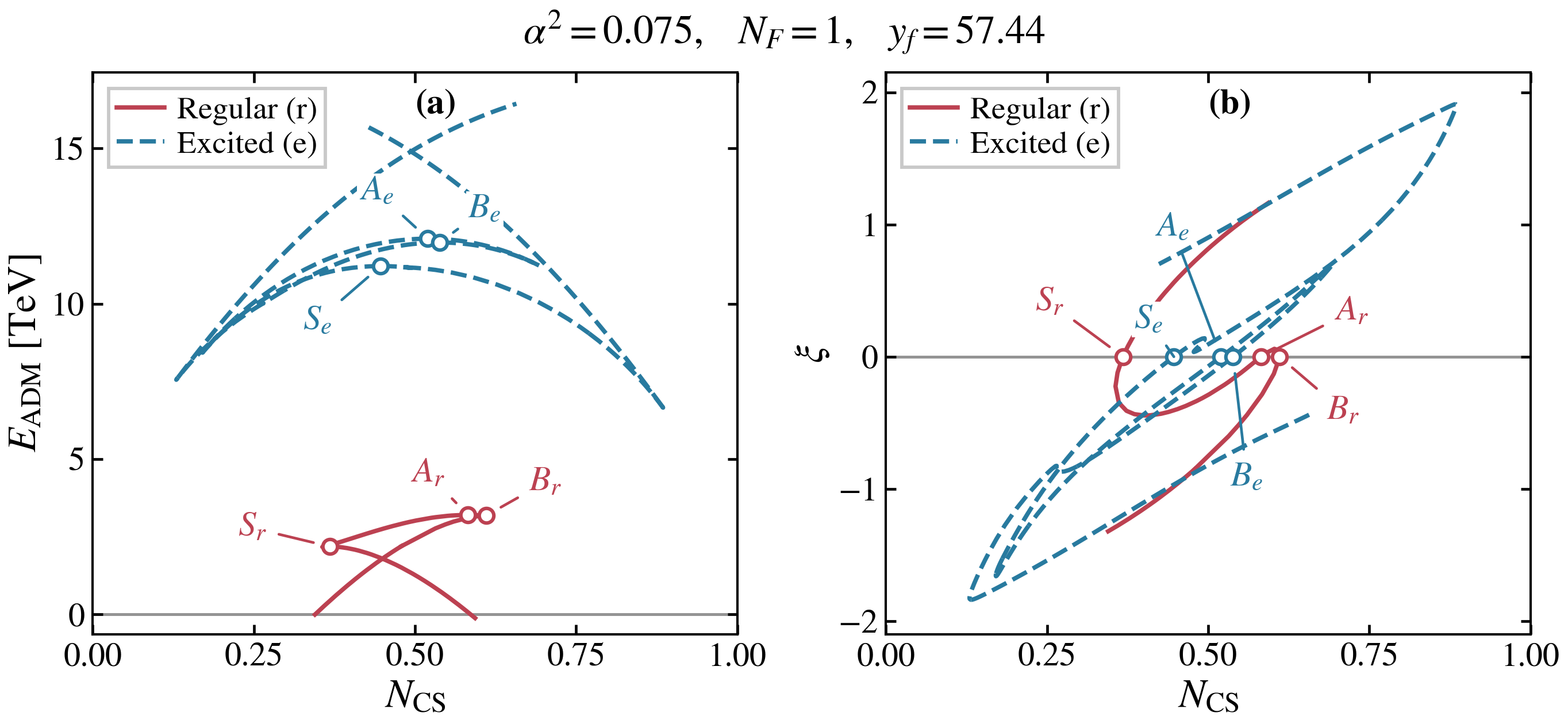}
\caption{Constrained ADM energy (a) and Lagrange multiplier $\xi$ (b) as functions of $N_{\rm CS}$ for $N_F=1$, $\alpha^2=0.075$, and $y_f=57.44$.
The solid red curves correspond to the constrained path through the regular sphaleron $S_r$, and the dashed blue curves to the path through the excited sphaleron $S_e$.
Circles mark the stationary solutions with $\xi=0$.}
\label{fig:barriers-r-e-alpha075}
\end{figure}

At fixed $N_F=1$ and $y_f=57.44$ we can follow a constrained path through either gravitational sphaleron. 
Figure~\ref{fig:barriers-r-e-alpha075} compares the two paths at $\alpha^2=0.075$. 
The excited branch has considerably higher ADM energies than the regular branch, while the zeros of $\xi$ allow us to identify the individual stationary solutions more clearly.
By Eq.~\eqref{eq:envelope}, each zero of $\xi$ is a stationary configuration on its path.

The red path passes through $S_r,A_r,B_r$ at $N_{\rm CS}\simeq0.368,0.582,0.611$. 
The blue path passes through $S_e,A_e,B_e$ at $0.447,0.520,0.539$. 
The subscripts identify the constrained path through the corresponding sphaleron.
On each path we assign $A$ and $B$ in order of increasing $N_{\rm CS}$ at the reference coupling. 
Thus both paths carry an additional stationary pair at the same values of all three external parameters.

\begin{figure}[H]
\centering
\includegraphics[width=\textwidth]{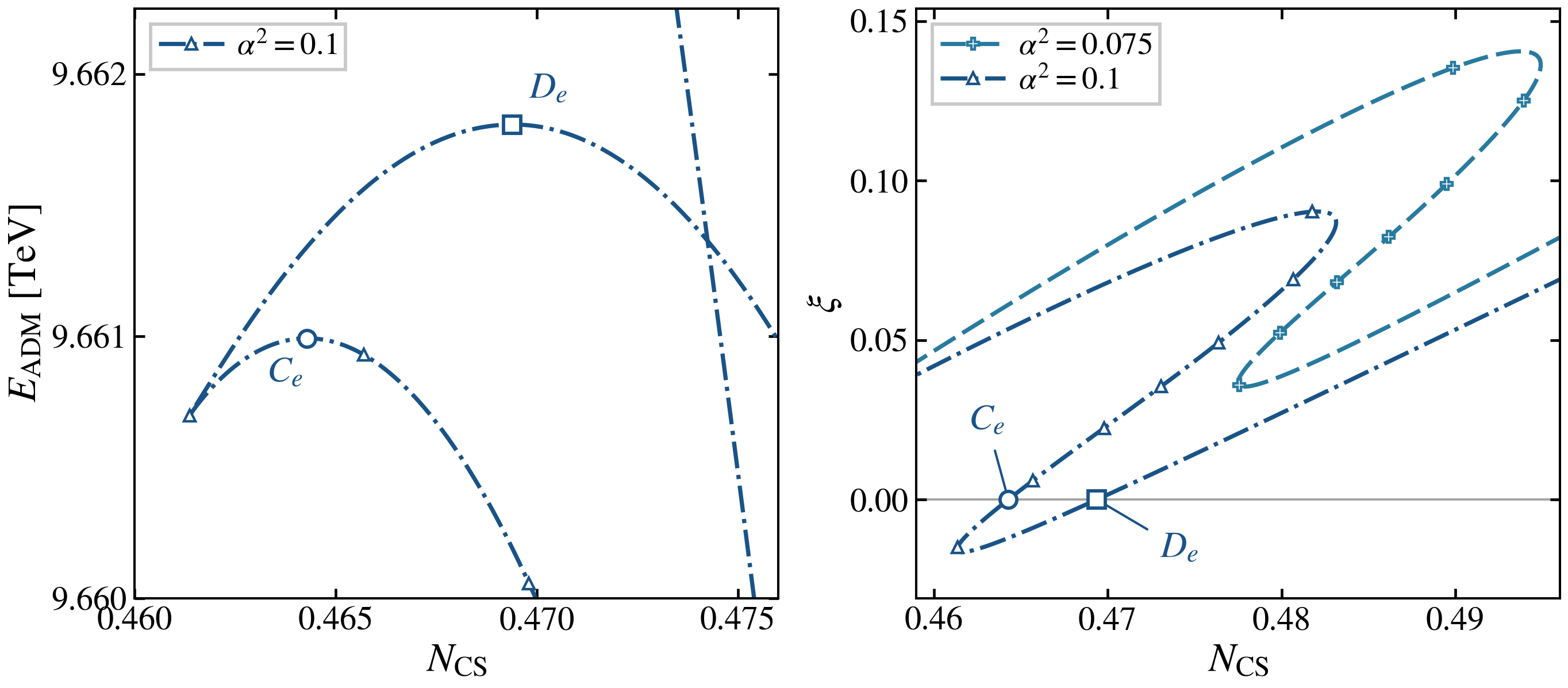}
\caption{Appearance of two additional stationary solutions on the excited branch for $N_F=1$ and $y_f=57.44$. 
The left panel shows the ADM energy at $\alpha^2=0.1$, while the right panel shows the Lagrange multiplier $\xi$ at $\alpha^2=0.075$ and $0.1$.
At $\alpha^2=0.1$, two additional zeros of $\xi$ identify the stationary solutions $C_e$ and $D_e$.}
\label{fig:excited-local-fold}
\end{figure}

On the excited branch, two further stationary solutions appear as the gravitational coupling increases. 
At $\alpha^2=0.075$, $\xi$ has a local minimum of approximately $0.0354$ at $N_{\rm CS}=0.4779$. 
At $\alpha^2=0.1$, $\xi$ crosses zero twice in this region, giving rise to two additional stationary solutions, $C_e$ and $D_e$.
Thus, at $\alpha^2=0.1$ we find five stationary solutions on the excited branch and three on the regular branch. 
Figure~\ref{fig:excited-local-fold} shows the appearance of $C_e$ and $D_e$ in more detail.
The two additional stationary solutions are estimated to appear near $\alpha^2\simeq 0.091$ at this Yukawa coupling.

\subsection{Excited branch (e)}
\label{sec:excited-branch}

\subsubsection[Yukawa dependence of the excited stationary solutions]{Yukawa dependence of the excited stationary solutions}
\label{sec:excited-yukawa}

\begin{figure}[H]
\centering
\includegraphics[width=\textwidth]{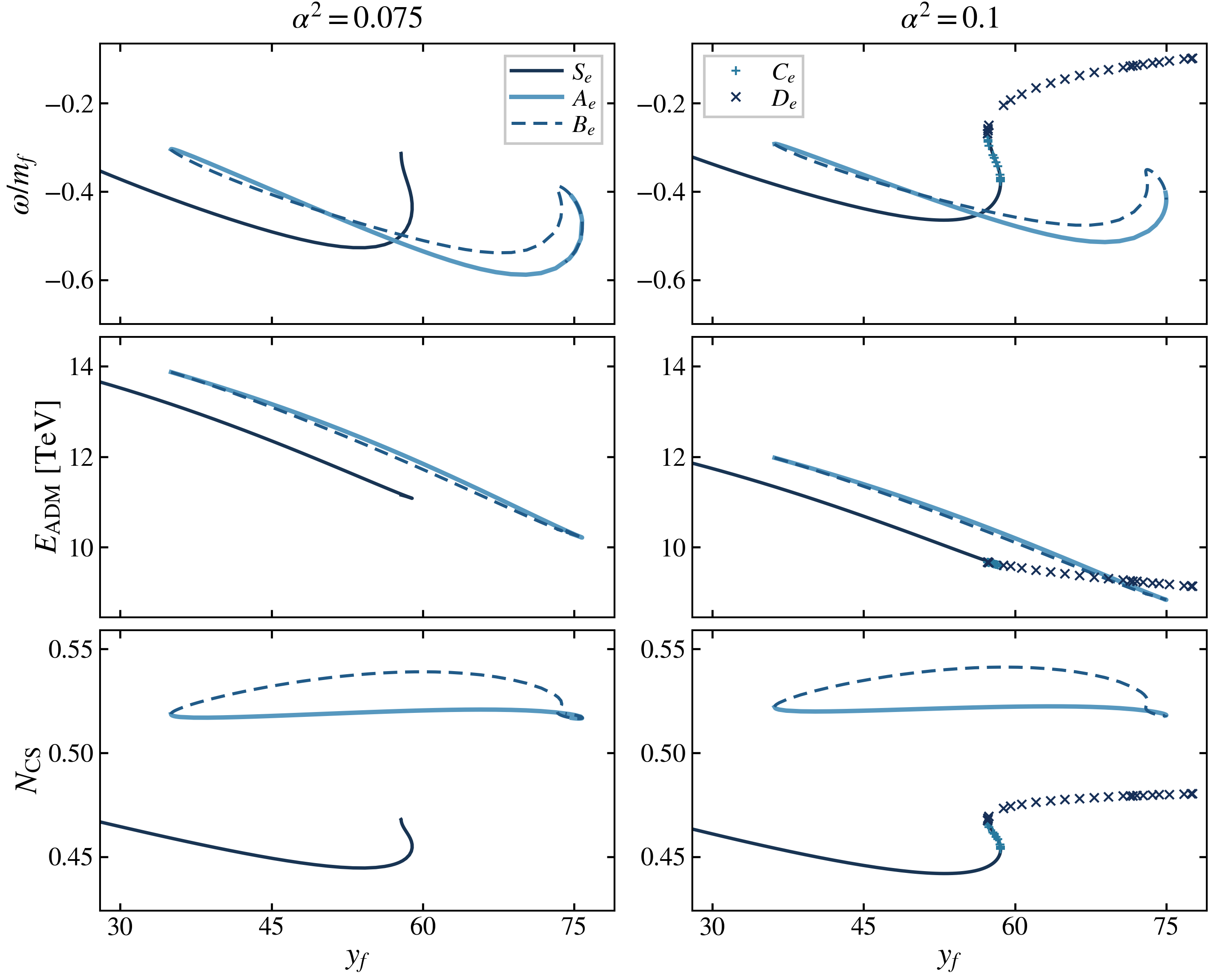}
\caption{Yukawa dependence of the stationary solutions on the excited branch for $N_F=1$ at $\alpha^2=0.075$ (left) and $0.1$ (right).
From top to bottom, the panels show the normalized fermion eigenvalue $\omega/m_f$, the ADM energy, and the Chern--Simons number.
The additional solutions $C_e$ and $D_e$ at $\alpha^2=0.1$ lie on the same connected family of solutions as $S_e$.}
\label{fig:stationary-yukawa-e}
\end{figure}

Figure~\ref{fig:stationary-yukawa-e} compares $S_e$ and the additional pair $A_e,B_e$ at the same gravitational couplings used for (r). 
At $\alpha^2=0.1$ the $A_e,B_e$ pair is present from $y_f\simeq36.2$, well below the onset of $A_r,B_r$ at $y_f\simeq54.3$. 
At $y_f=50$, for example, the computed $A_e,B_e$ energies are $11.026$ and $10.952\,\mathrm{TeV}$ and their normalized eigenvalues both lie near $-0.403$. 
Their Chern--Simons numbers, $0.521$ and $0.539$, distinguish the two solutions
more clearly.

At $\alpha^2=0.075$ and $0.1$, the solutions $A_e$ and $B_e$ merge at approximately $y_f=75.8$ and $75.0$, respectively, while the fermionic state remains localized.
Their energies remain positive throughout the displayed range. 
At $\alpha^2=0.1$, the additional stationary solutions $C_e$ and $D_e$ shown in Fig.~\ref{fig:excited-local-fold} lie on parts of the solution family connected to $S_e$ that turn back as $y_f$ varies.
The stationary solutions $S_e$, $C_e$ and $D_e$
can therefore exist at the same Yukawa coupling, although they belong to a single continuous family of solutions.

\subsubsection[\texorpdfstring{Level crossing, energy balance and endpoint of $S_e$}{Level crossing, energy balance and endpoint of Se}]{Level crossing, energy balance and strong localization
of $S_e$}
\label{sec:excited-endpoint}

\begin{figure}[H]
\centering
\includegraphics[width=.79\textwidth]{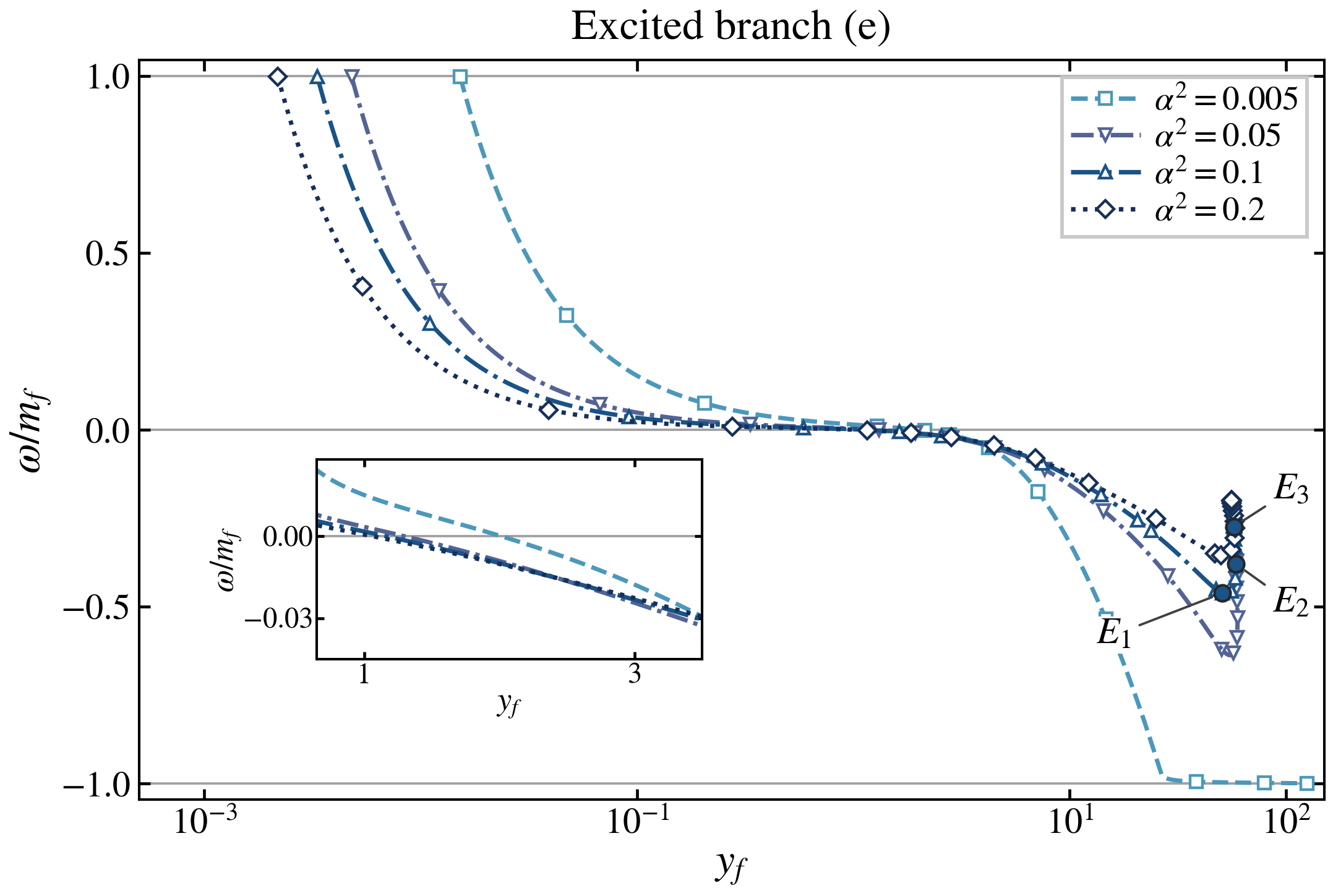}
\caption{Normalized eigenvalue $\omega/m_f$ of the sphaleron $S_e$ as a function of $y_f$ at fixed $\alpha^2$. 
The inset resolves the zero crossings. 
The points $E_i$ select the radial profiles in Fig.~\ref{fig:profileP}.}
\label{fig:yukawa-omega-e}
\end{figure}

Figure~\ref{fig:yukawa-omega-e} shows how the fermionic eigenvalue of $S_e$ changes with the Yukawa coupling, including the regime where the solutions become strongly localized near the origin.

For $\alpha^2=0.005$, the fermion level continues downward until it reaches the negative continuum, where the localized state is lost.
For $\alpha^2=0.05$, $0.1$, and $0.2$, gravity changes the evolution before this happens:
the branch turns around in $y_f$ while the fermion is still bound.
Along the returning part of $S_e$, $\sigma(0)$ decreases strongly and the matter fields concentrate near the origin.

On (e), the value of $y_f$ at which $\omega=0$ varies appreciably with $\alpha^2$ (Table~\ref{tab:zero-crossings}).
At $\alpha^2=0.05$, the zero crossing on the excited branch occurs at a larger Yukawa coupling than on the regular branch, whereas at $\alpha^2=0.1$ it occurs at a slightly smaller Yukawa coupling.

\begin{table}[!htbp]
\centering
\caption{Yukawa couplings at which the fermionic eigenvalue $\omega$ crosses zero on the regular and excited sphaleron branches, as
shown in Figs.~\ref{fig:yukawa-omega-r} and~\ref{fig:yukawa-omega-e}.}
\label{tab:zero-crossings}
\vspace{0.2cm}
\begin{tabular}{c|cc}
\toprule
$\alpha^2$ & Regular branch (r) & Excited branch (e) \\
\midrule
$0.005$  & $1.19675$ & $2.01025$ \\
$0.05$   & $1.18175$ & $1.29181$ \\
$0.10$   & $1.16462$ & $1.15544$ \\
$0.20$   & $1.12707$ & $1.05551$ \\
\bottomrule
\end{tabular}
\end{table}

On the excited branch, gravity has a much stronger influence on the solutions as the Yukawa coupling is varied.
As the solutions become increasingly concentrated near the origin, both the positive energy of the bosonic fields and the magnitude of the negative fermionic contribution increase considerably.
Although these contributions nearly cancel, the total ADM energy remains positive, approaching values of about 14, 10, and 7 TeV for $\alpha^2=0.05$, $0.1$, and $0.2$, respectively.
This behavior reflects the increasingly strong gravitational effects near the center of the solutions.

\begin{figure}[H]
    \centering
    \includegraphics[width=\textwidth]
    {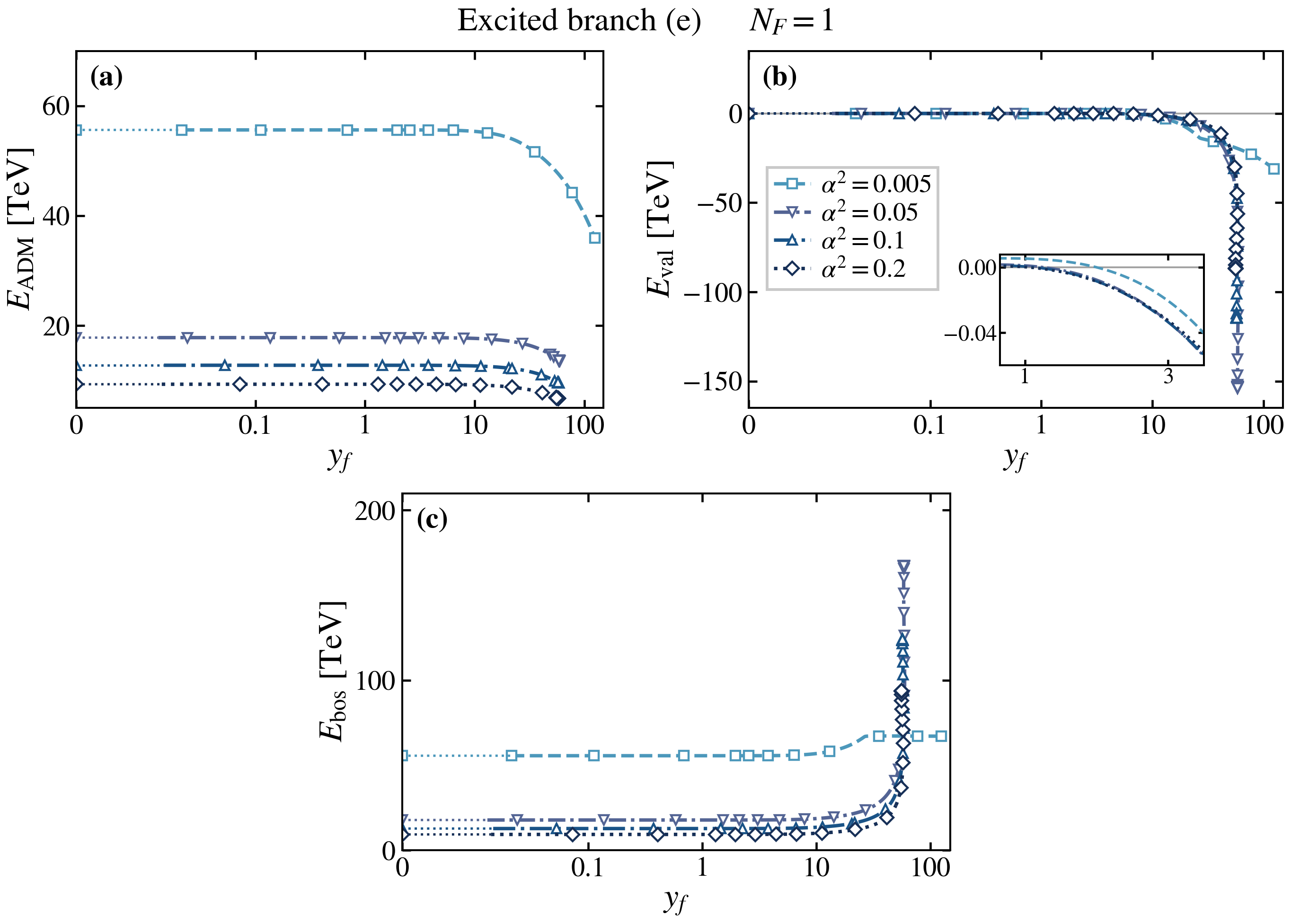}
\caption{Total ADM energy (a), fermionic contribution (b), and bosonic contribution (c) of $S_e$ as functions of $y_f$ at the same gravitational couplings as in Fig.~\ref{fig:yukawa-energy-lower}.}
    \label{fig:yukawa-energy-upper}
\end{figure}

For $\alpha^2=0.1$, the excited branch $S_e$
has
a turning point at $y_f=58.5769$, with $\omega/M_W=-48.0284$.
Along the returning part of the branch,
the solutions become increasingly concentrated near the origin, and $\sigma(0)$ approaches zero.
This behavior is illustrated by the configurations $E_1$, $E_2$, and $E_3$ in Table \ref{tab:representative-points}, which show how the solutions approach the limiting configuration.

Section~\ref{sec:radial-profiles} compares these profiles with those on (r) and examines the curvature near the origin as $S_e$ approaches its limiting configuration.

\section[Radial profiles on the regular and excited branches]{Radial profiles on the regular and excited branches}
\label{sec:radial-profiles}

We now examine the radial profiles of the matter and metric fields on the regular and excited branches, comparing stationary solutions at common couplings and investigating the possible development of a curvature singularity on the excited branch.

\subsection[Stationary solutions at common couplings]{Stationary solutions at common couplings}
\label{sec:profiles-fixed}

\begin{figure}[H]
\centering
\includegraphics[width=\textwidth]{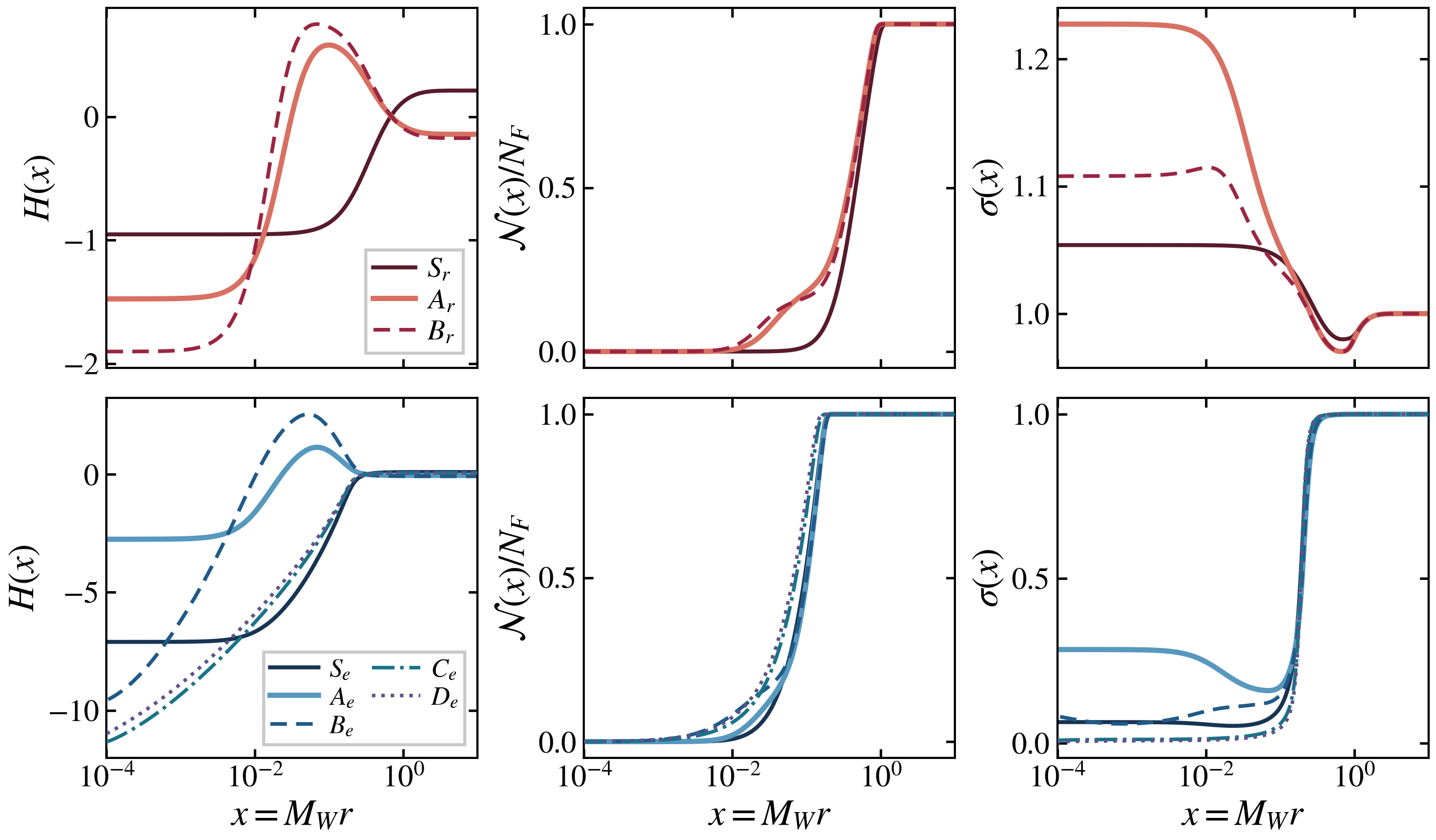}
\caption{Radial Higgs amplitude $H(x)$, fraction of the fermion number enclosed within $x$, and metric function $\sigma(x)$ at $N_F=1$, $\alpha^2=0.1$ and $y_f=57.44$.}
\label{fig:stationary-radial}
\end{figure}

Figure~\ref{fig:stationary-radial} compares $S_r$, $A_r$, $B_r$ and $S_e$, $A_e$, $B_e$, $C_e$, $D_e$
at $N_F=1$, $\alpha^2=0.1$ and $y_f=57.44$. 
The radius enclosing half the fermion number is $x\simeq0.37$--$0.46$ for $S_r$, $A_r$,
$B_r$
and $0.094$--$0.101$ for $S_e$, $A_e$, $B_e$; it is smaller for $C_e$ and $D_e$.
For $A_e$ and $B_e$, half of the fermion number is enclosed within nearly the same radius, 
although the metric function $\sigma$ takes considerably different values at the center,
about 0.28 and 0.095, respectively.
The solutions $C_e$ and $D_e$ exhibit larger magnitudes of the Higgs field near the origin and smaller values of $\sigma(0)$ than the other solutions on the excited branch.
Even when their total energies are similar, the solutions can differ considerably in their Higgs
fields and spacetime geometries near the origin.

\subsection[Profiles along the regular sphaleron branch]{Profiles along the regular sphaleron branch}
\label{sec:profiles-r}

Table~\ref{tab:representative-points} lists representative solutions on the regular and excited sphaleron branches, denoted by $R_i$ and $E_i$, respectively.

\begin{table}[!htbp]
\centering
\caption{Representative $N_F=1$, $\alpha^2=0.1$ solutions used in
Figs.~\ref{fig:profileL} and \ref{fig:profileP}.}
\label{tab:representative-points}
\vspace{0.2cm}
\begin{tabular}{c|rrrrrr}
\toprule
Point & $y_f$ & $\omega/M_W$ & $\omega$ [GeV]
      & $E_{\rm ADM}$ [TeV] & $N_{\min}$ & $\sigma(0)$ \\
\midrule
$R_1$ & $10.0105$ & $-7.0487$   & $-566.45$   & $8.35062$  & $0.89098$ & $0.87865$ \\
$R_2$ & $40.6609$ & $-70.6658$  & $-5678.88$  & $4.81990$  & $0.94451$ & $0.99376$ \\
$R_3$ & $70.0073$ & $-151.6680$ & $-12188.42$ & $-0.01159$ & $1.00000$ & $1.08095$ \\
$E_1$ & $50.6161$ & $-50.6346$  & $-4069.12$  & $10.23521$ & $0.26182$ & $0.09640$ \\
$E_2$ & $58.5769$ & $-48.0284$  & $-3859.68$  & $9.59383$  & $0.21410$ & $0.04446$ \\
$E_3$ & $57.3909$ & $-33.9961$  & $-2732.01$  & $9.66277$  & $0.18536$ & $6.19\times10^{-4}$ \\
\bottomrule
\end{tabular}
\end{table}

\begin{figure}[H]
\centering
\includegraphics[width=\textwidth]{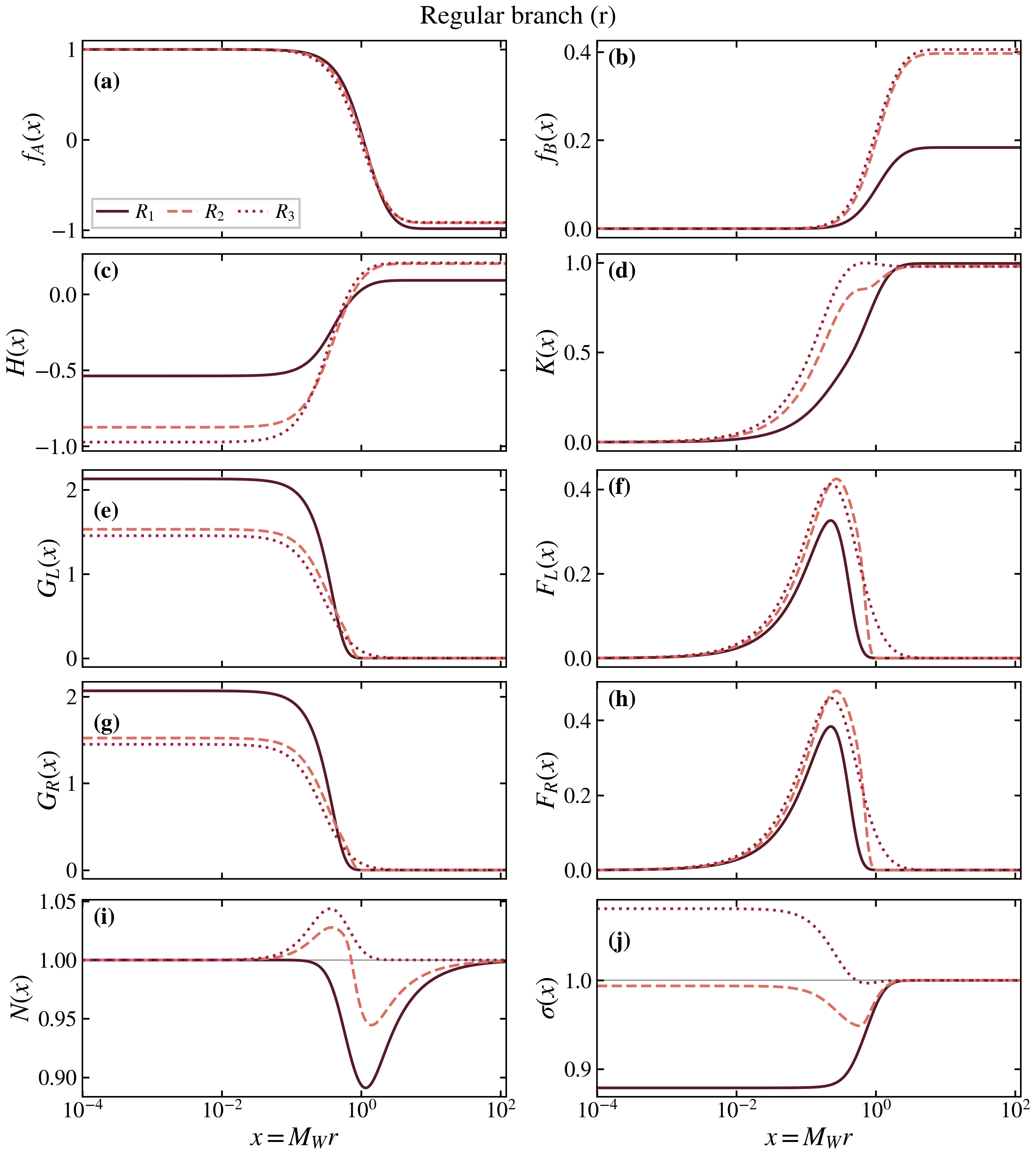}
\caption{Profiles of the gauge functions $f_A,f_B$, Higgs functions $H,K$, fermion functions $G_L,F_L,G_R,F_R$, and metric functions $N,\sigma$ for solutions $R_1$, $R_2$, and $R_3$ on (r) in Fig.~\ref{fig:yukawa-omega-r}.
Their parameters and global observables are listed in Table~\ref{tab:representative-points}.}
\label{fig:profileL}
\end{figure}

Figure~\ref{fig:profileL} displays the gauge, Higgs, fermion, and metric profiles for the three solutions $R_1$, $R_2$, $R_3$.
The solutions remain smooth and localized throughout the range shown.
The gauge field $f_A$ retains its characteristic sphaleron-like profile, whereas $f_B$, $H$, and $K$ change appreciably as the Yukawa coupling is increased.
The fermion amplitudes remain localized in the core region and decay rapidly at large radius.

The solutions change qualitatively along the branch.
For $R_1$, the metric function $N(x)$ displays the familiar dip below unity, while $\sigma(0)<1$.
For the more strongly coupled solutions, $N(x)$ rises above unity in the inner region, and for $R_3$, $\sigma(x)$ also exceeds unity near the origin.
Since $N>1$ corresponds to $\mu(x)<0$, this indicates that negative contributions to the energy density have become sufficiently important to make the enclosed mass negative.

\subsection[Profiles and central curvature on the excited branch]{Profiles and central curvature on the excited branch}
\label{sec:profiles-e}

\begin{figure}[H]
\centering
\includegraphics[width=\textwidth]{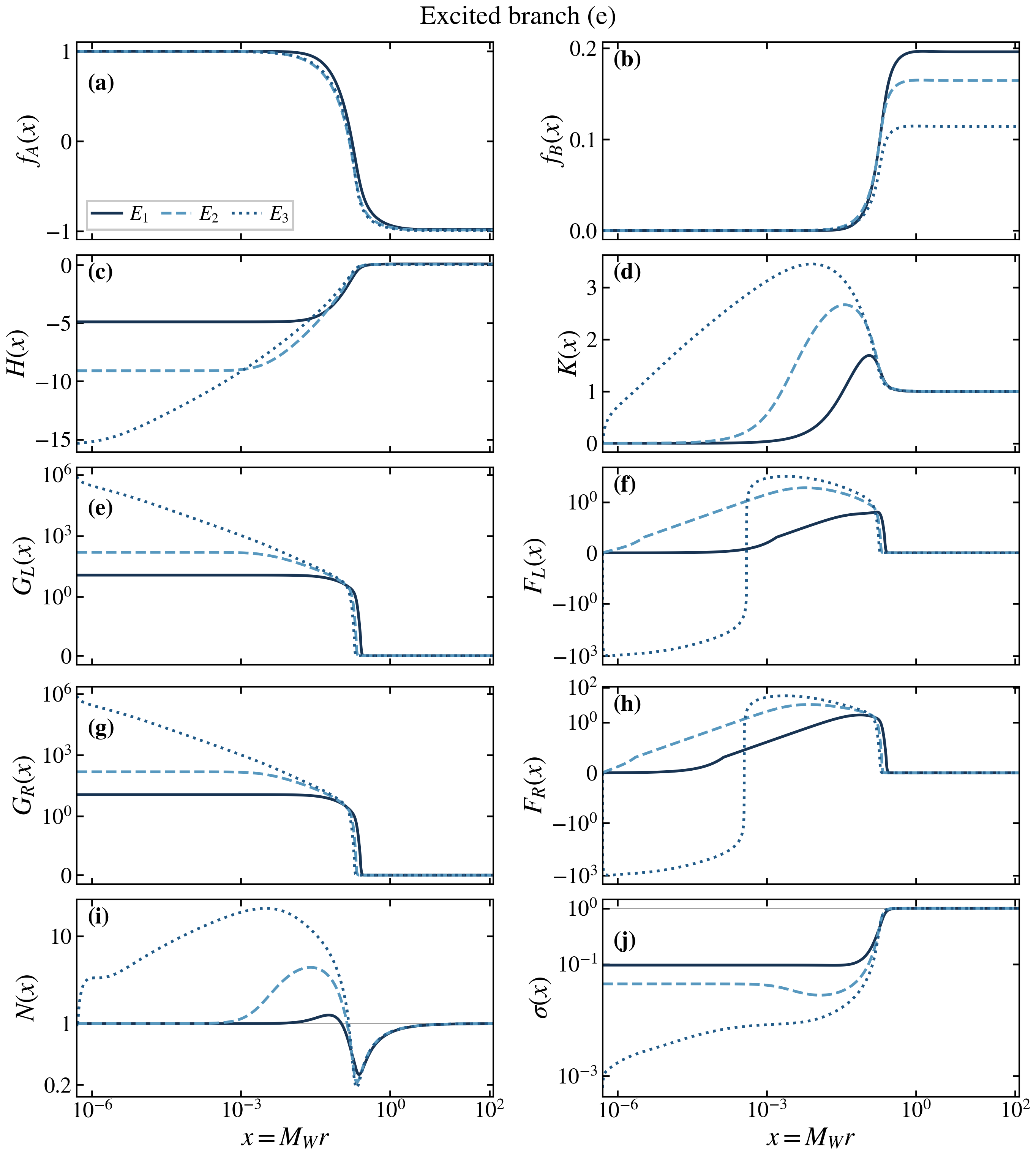}
\caption{Profiles of the gauge, Higgs, fermion, and metric functions for configurations $E_1$, $E_2$, and $E_3$ on (e) in Fig.~\ref{fig:yukawa-omega-e}.
The increasing concentration of the matter fields near the origin is accompanied by pronounced changes in the metric.}
\label{fig:profileP}
\end{figure}

Figure~\ref{fig:profileP} shows the profiles of the representative configurations on (e).
Their behavior differs markedly from that on (r).
The solutions become increasingly concentrated toward the origin as one moves from $E_1$ to $E_3$.
As the fermions become increasingly concentrated near the origin, their amplitudes grow strongly to preserve the normalization of the fermionic state.

The Higgs fields also develop increasingly large amplitudes near the origin.
At the same time, the metric function $N(x)$ rises well above unity in the inner region before developing a deep minimum, while $\sigma(0)$ becomes very small for $E_3$.
These pronounced changes in the matter fields and the metric indicate increasingly strong gravitational effects.
These increasingly strong variations of the fields raise the question of whether the limiting configuration remains regular.
We therefore examined its limiting behavior separately using different numerical resolutions and the curvature invariants.

At $\alpha^2=0.1$, we followed the curvature toward $\rho=0$ to characterize the limiting configuration.
The Ricci and Kretschmann scalars grow increasingly strongly toward the origin.
Our numerical analysis yields the following estimates for the limiting configuration of $S_e$:
\begin{equation}
 y_{f,*}=57.3882\pm0.0008,
 \qquad
 N_{\min,*}\simeq0.1847,
 \qquad
 \max_x\frac{2\mu(x)}{x}\simeq0.8153.
 \label{eq:singular-endpoint}
\end{equation}
In the resolved region
$10^{-4}\lesssim x\lesssim10^{-2}$, the curvature behaves approximately as
\begin{equation}
 |R|/M_W^2\propto x^{-2.0},
 \qquad
 \mathcal K/M_W^4\propto x^{-3.8},
 \label{eq:curvature-scaling}
\end{equation}
where $\mathcal K=R_{\mu\nu\rho\sigma}R^{\mu\nu\rho\sigma}$.
Thus the curvature appears to diverge at the origin, whereas $N(x)$ remains strictly positive.
The limiting configuration therefore appears to develop a central curvature singularity.
The $\alpha^2=0.05$ and $0.2$ branches show the same qualitative trend.

\section{Discussion}
\label{sec:discussion}

We have constructed self-consistent gravitating electroweak sphalerons including the influence of occupied fermion states on the gauge and Higgs fields and the spacetime geometry.
We find that sufficiently strong fermionic backreaction can substantially modify the sphaleron barrier and generate additional stationary solutions.
Similar effects have been observed in self-gravitating Skyrmion–fermion systems \cite{Dzhunushaliev:2024iag,Dzhunushaliev:2024kti}, where fermionic backreaction also leads to solutions with zero or negative ADM energy.

Unlike the Skyrmion, the electroweak sphaleron is an unstable saddle-point solution rather than a topologically stable soliton.
Moreover, the gauge and Higgs fields introduce additional degrees of freedom.
On the excited branch (e) the rescaled bosonic core approaches $\mathrm{BM}_1$ as $\alpha\to 0$.
The normalizable fermionic zero mode is recovered by taking the test-field limit $N_F\to 0$ before $\alpha\to 0$.
This limit differs fundamentally from the behavior at large Yukawa coupling and fixed gravitational coupling, where the fermions remain important and the solutions appear to approach a configuration with a central curvature singularity.

The large-$y_f$ solutions explore the nonlinear field equations far beyond the perturbative Standard Model regime.
They are useful for mapping the mathematical solution space and the limiting behavior of the solutions,
but should not be interpreted as quantitatively realistic heavy Standard Model fermion states.

The zero- and negative-ADM-energy configurations do not contradict a standard positive-energy statement within the present effective model \cite{Witten:1981mf}: the occupied negative-energy level produces regions that violate the hypotheses of the usual theorem \cite{Kontou:2020bta}.
Their numerical existence is nevertheless distinct from their interpretation as quantum states.
In the present classical mean-field treatment the same normalized fermion level is kept occupied as it is followed continuously through $\omega=0$.
Once $\omega<0$, however, its interpretation as a particle or hole state depends on the definition of the fermionic vacuum and on the spectral asymmetry.
Moreover, the renormalized Dirac-sea and vacuum-polarization contributions are not included here \cite{Niemi:1984vz,Diakonov:1993ru}.
The negative values of $E_{\rm ADM}$ obtained in the present calculation should therefore not be identified with the fully renormalized energy of a physical Standard Model state.

The constrained energy curves and the zeros of $\xi$ allow us to identify distinct stationary solutions at the same $N_F$, $y_f$ and $\alpha^2$.
Determining which constrained extremum has the lowest energy at each $N_{\rm CS}$ would require a comparison with all competing paths.

The appearance of additional stationary solutions at sufficiently strong Yukawa coupling raises the question of whether fermionic backreaction can change the stability properties of the electroweak sphaleron.
In particular, whether the original sphaleron or any of the new solutions can become stable requires a full perturbative stability analysis \cite{Vachaspati:1992fi,Earnshaw:1994jj,Naculich:1995cb}.

In conclusion, we note, that the present work should be extended by taking into account the physical value of the weak mixing angle and realistic Standard Model fermions. We hope to address this issue in the near future.

\section*{Acknowledgment}
We would like to gratefully acknowledge discussions with Burkhard Kleihaus and Eugen Radu.
Y.S. gratefully acknowledges support by the CAS President's International Fellowship Initiative (PIFI) for visiting scientists, grant number 2027PVA0050. We acknowledge the use of the HPC cluster ROSA at the University of Oldenburg, jointly funded by the Deutsche Forschungsgemeinschaft (DFG, INST 184/225-1 FUGG) and the Ministry of Science and Culture (MWK) of Lower Saxony.

\appendix
\section{Coordinate components in radial gauge}
\label{app:components}

Coordinate indices are ordered as $(t,r,\theta,\phi)$.
The indices $a,i=1,2,3$ label isospin and spatial Cartesian components,
respectively. A prime denotes $\dd/\dd x$, where $x=M_W r$.
We list the nonzero components. 

\begin{align}
g_{tt}&=-\sigma^2N,&
g_{rr}&=N^{-1},&
g_{\theta\theta}&=r^2,&
g_{\phi\phi}&=r^2\sin^2\theta,\\
g^{tt}&=-\frac1{\sigma^2N},&
g^{rr}&=N,&
g^{\theta\theta}&=\frac1{r^2},&
g^{\phi\phi}&=\frac1{r^2\sin^2\theta}.
\end{align}

\begin{align}
W_t^a&=0,\quad W_r^a=0,\\
W_\theta^1&=\frac1{g_{\mathrm{YM}}}
 \left[f_B\cos\theta\cos\phi+(1-f_A)\sin\phi\right],\\
W_\theta^2&=\frac1{g_{\mathrm{YM}}}
 \left[f_B\cos\theta\sin\phi-(1-f_A)\cos\phi\right],\\
W_\theta^3&=-\frac{f_B\sin\theta}{g_{\mathrm{YM}}},\\
W_\phi^1&=\frac{\sin\theta}{g_{\mathrm{YM}}}
 \left[(1-f_A)\cos\theta\cos\phi-f_B\sin\phi\right],\\
W_\phi^2&=\frac{\sin\theta}{g_{\mathrm{YM}}}
 \left[(1-f_A)\cos\theta\sin\phi+f_B\cos\phi\right],\\
W_\phi^3&=-\frac{(1-f_A)\sin^2\theta}{g_{\mathrm{YM}}}.
\end{align}

\begin{align}
e^{\hat0}{}_t&=\sigma\sqrt N,\\
e^{\hat1}{}_r&=\frac{\sin\theta\cos\phi}{\sqrt N},&
e^{\hat1}{}_\theta&=r\cos\theta\cos\phi,&
e^{\hat1}{}_\phi&=-r\sin\theta\sin\phi,\\
e^{\hat2}{}_r&=\frac{\sin\theta\sin\phi}{\sqrt N},&
e^{\hat2}{}_\theta&=r\cos\theta\sin\phi,&
e^{\hat2}{}_\phi&=r\sin\theta\cos\phi,\\
e^{\hat3}{}_r&=\frac{\cos\theta}{\sqrt N},&
e^{\hat3}{}_\theta&=-r\sin\theta.
\end{align}

In the chiral basis
$\gamma^5=-\ii\gamma^{\hat0}\gamma^{\hat1}\gamma^{\hat2}\gamma^{\hat3}
=\operatorname{diag}(-1,-1,1,1)$, with $q_L$ in the upper and
$q_R$ in the lower Weyl block, the nonzero row--column entries are
\begin{align}
(\gamma^{\hat0})_{13}&=(\gamma^{\hat0})_{24}=1,&
(\gamma^{\hat0})_{31}&=(\gamma^{\hat0})_{42}=-1,\\
(\gamma^{\hat1})_{14}&=(\gamma^{\hat1})_{23}
=(\gamma^{\hat1})_{32}=(\gamma^{\hat1})_{41}=-1,\\
(\gamma^{\hat2})_{14}&=(\gamma^{\hat2})_{32}=\ii,&
(\gamma^{\hat2})_{23}&=(\gamma^{\hat2})_{41}=-\ii,\\
(\gamma^{\hat3})_{13}&=(\gamma^{\hat3})_{31}=-1,&
(\gamma^{\hat3})_{24}&=(\gamma^{\hat3})_{42}=1,
\end{align}
\begin{align}
(\gamma^t)_{13}&=(\gamma^t)_{24}=\frac1{\sigma\sqrt N},&
(\gamma^t)_{31}&=(\gamma^t)_{42}=-\frac1{\sigma\sqrt N},
\end{align}
\begin{align}
(\gamma^r)_{13}&=(\gamma^r)_{31}=-\sqrt N\cos\theta,&
(\gamma^r)_{14}&=(\gamma^r)_{32}
=-\sqrt N\sin\theta\,\e^{-\ii\phi},\\
(\gamma^r)_{23}&=(\gamma^r)_{41}
=-\sqrt N\sin\theta\,\e^{\ii\phi},&
(\gamma^r)_{24}&=(\gamma^r)_{42}=\sqrt N\cos\theta,
\end{align}
\begin{align}
(\gamma^\theta)_{13}&=(\gamma^\theta)_{31}=\frac{\sin\theta}{r},&
(\gamma^\theta)_{14}&=(\gamma^\theta)_{32}
=-\frac{\cos\theta\,\e^{-\ii\phi}}{r},\\
(\gamma^\theta)_{23}&=(\gamma^\theta)_{41}
=-\frac{\cos\theta\,\e^{\ii\phi}}{r},&
(\gamma^\theta)_{24}&=(\gamma^\theta)_{42}=-\frac{\sin\theta}{r},
\end{align}
\begin{align}
(\gamma^\phi)_{14}&=(\gamma^\phi)_{32}
=\frac{\ii\e^{-\ii\phi}}{r\sin\theta},&
(\gamma^\phi)_{23}&=(\gamma^\phi)_{41}
=-\frac{\ii\e^{\ii\phi}}{r\sin\theta}.
\end{align}

\begin{align}
\omega_t{}^{\hat0\hat1}
 &=M_W\left(N\sigma'+\frac{\sigma N'}2\right)
   \sin\theta\cos\phi,\\
\omega_t{}^{\hat0\hat2}
 &=M_W\left(N\sigma'+\frac{\sigma N'}2\right)
   \sin\theta\sin\phi,\\
\omega_t{}^{\hat0\hat3}
 &=M_W\left(N\sigma'+\frac{\sigma N'}2\right)\cos\theta,\\
\omega_\theta{}^{\hat1\hat3}&=-(1-\sqrt N)\cos\phi,&
\omega_\theta{}^{\hat2\hat3}&=-(1-\sqrt N)\sin\phi,\\
\omega_\phi{}^{\hat1\hat2}&=(1-\sqrt N)\sin^2\theta,\\
\omega_\phi{}^{\hat1\hat3}
 &=(1-\sqrt N)\sin\theta\cos\theta\sin\phi,\\
\omega_\phi{}^{\hat2\hat3}
 &=-(1-\sqrt N)\sin\theta\cos\theta\cos\phi.
\end{align}

Writing
\[
 C_t(x)=\frac{M_W}{2}\left(N\sigma'+\frac{\sigma N'}{2}\right),
\]
the spinor connection has $\Omega_r=0$ and
\begin{align}
(\Omega_t)_{11}&= C_t\cos\theta,&
(\Omega_t)_{22}&=-C_t\cos\theta,\\
(\Omega_t)_{12}&= C_t\sin\theta\,\e^{-\ii\phi},&
(\Omega_t)_{21}&= C_t\sin\theta\,\e^{\ii\phi},\\
(\Omega_t)_{33}&=-C_t\cos\theta,&
(\Omega_t)_{44}&= C_t\cos\theta,\\
(\Omega_t)_{34}&=-C_t\sin\theta\,\e^{-\ii\phi},&
(\Omega_t)_{43}&=-C_t\sin\theta\,\e^{\ii\phi}.
\end{align}
\begin{align}
(\Omega_\theta)_{12}&=\frac{1-\sqrt N}{2}\e^{-\ii\phi},&
(\Omega_\theta)_{21}&=-\frac{1-\sqrt N}{2}\e^{\ii\phi},\\
(\Omega_\theta)_{34}&=\frac{1-\sqrt N}{2}\e^{-\ii\phi},&
(\Omega_\theta)_{43}&=-\frac{1-\sqrt N}{2}\e^{\ii\phi},
\end{align}
\begin{align}
(\Omega_\phi)_{11}&=\frac{\ii}{2}(1-\sqrt N)\sin^2\theta,&
(\Omega_\phi)_{22}&=-\frac{\ii}{2}(1-\sqrt N)\sin^2\theta,\\
(\Omega_\phi)_{12}
 &=-\frac{\ii}{2}(1-\sqrt N)\sin\theta\cos\theta\,\e^{-\ii\phi},&
(\Omega_\phi)_{21}
 &=-\frac{\ii}{2}(1-\sqrt N)\sin\theta\cos\theta\,\e^{\ii\phi},\\
(\Omega_\phi)_{33}&=\frac{\ii}{2}(1-\sqrt N)\sin^2\theta,&
(\Omega_\phi)_{44}&=-\frac{\ii}{2}(1-\sqrt N)\sin^2\theta,\\
(\Omega_\phi)_{34}
 &=-\frac{\ii}{2}(1-\sqrt N)\sin\theta\cos\theta\,\e^{-\ii\phi},&
(\Omega_\phi)_{43}
 &=-\frac{\ii}{2}(1-\sqrt N)\sin\theta\cos\theta\,\e^{\ii\phi}.
\end{align}

\section{Matter-field components and covariant derivatives}
\label{app:derivatives}

We order the spin--isospin components as
$(\uparrow u,\uparrow d,\downarrow u,\downarrow d)$, so that
\begin{equation}
 (\chi_h)_1=(\chi_h)_4=0,\qquad
 (\chi_h)_2=\frac{1}{\sqrt{2}},\qquad
 (\chi_h)_3=-\frac{1}{\sqrt{2}}.
\end{equation}
We write the common factor as
\[
 Q(t)=\frac{M_W^{3/2}}{\sqrt{2}}\,\e^{-\ii\omega t}
\]
and use $C_t(x)$ from Appendix~\ref{app:components}.
\begin{align}
 q_{L,1}&=-\ii Q F_L\sin\theta\,\e^{-\ii\phi},&
 q_{L,2}&=Q(G_L+\ii F_L\cos\theta),\\
 q_{L,3}&=Q(-G_L+\ii F_L\cos\theta),&
 q_{L,4}&=\ii Q F_L\sin\theta\,\e^{\ii\phi},\\
 q_{R,1}&=-Q F_R\sin\theta\,\e^{-\ii\phi},&
 q_{R,2}&=\ii Q(G_R-\ii F_R\cos\theta),\\
 q_{R,3}&=\ii Q(-G_R-\ii F_R\cos\theta),&
 q_{R,4}&=Q F_R\sin\theta\,\e^{\ii\phi}.
\end{align}

The time derivatives are
\begin{align}
 (\mathcal D_t q_L)_1
 &=-Q(\omega F_L+C_tG_L)\sin\theta\,\e^{-\ii\phi},\\
 (\mathcal D_t q_L)_2
 &=Q\big[-\ii(\omega G_L-C_tF_L)
         +(\omega F_L+C_tG_L)\cos\theta\big],\\
 (\mathcal D_t q_L)_3
 &=Q\big[\ii(\omega G_L-C_tF_L)
         +(\omega F_L+C_tG_L)\cos\theta\big],\\
 (\mathcal D_t q_L)_4
 &=Q(\omega F_L+C_tG_L)\sin\theta\,\e^{\ii\phi},
\end{align}
\begin{align}
 (\nabla_t q_R)_1
 &=\ii Q(\omega F_R+C_tG_R)\sin\theta\,\e^{-\ii\phi},\\
 (\nabla_t q_R)_2
 &=\ii Q\big[-\ii(\omega G_R-C_tF_R)
            -(\omega F_R+C_tG_R)\cos\theta\big],\\
 (\nabla_t q_R)_3
 &=\ii Q\big[\ii(\omega G_R-C_tF_R)
            -(\omega F_R+C_tG_R)\cos\theta\big],\\
 (\nabla_t q_R)_4
 &=-\ii Q(\omega F_R+C_tG_R)\sin\theta\,\e^{\ii\phi}.
\end{align}

The radial derivatives are
\begin{align}
 (\mathcal D_r q_L)_1&=-\ii M_W Q F_L'\sin\theta\,\e^{-\ii\phi},&
 (\mathcal D_r q_L)_2&=M_W Q(G_L'+\ii F_L'\cos\theta),\\
 (\mathcal D_r q_L)_3&=M_W Q(-G_L'+\ii F_L'\cos\theta),&
 (\mathcal D_r q_L)_4&=\ii M_W Q F_L'\sin\theta\,\e^{\ii\phi},\\
 (\nabla_r q_R)_1&=-M_W Q F_R'\sin\theta\,\e^{-\ii\phi},&
 (\nabla_r q_R)_2&=\ii M_W Q(G_R'-\ii F_R'\cos\theta),\\
 (\nabla_r q_R)_3&=\ii M_W Q(-G_R'-\ii F_R'\cos\theta),&
 (\nabla_r q_R)_4&=M_W Q F_R'\sin\theta\,\e^{\ii\phi}.
\end{align}

The angular derivatives of the right-handed field are
\begin{align}
 (\nabla_\theta q_R)_1
 &=-\frac{\ii Q}{2}
   \big[(1-\sqrt N)G_R-\ii(1+\sqrt N)F_R\cos\theta\big]\e^{-\ii\phi},\\
 (\nabla_\theta q_R)_2
 &=-\frac{Q}{2}(1+\sqrt N)F_R\sin\theta,\\
 (\nabla_\theta q_R)_3
 &=-\frac{Q}{2}(1+\sqrt N)F_R\sin\theta,\\
 (\nabla_\theta q_R)_4
 &=-\frac{\ii Q}{2}
   \big[(1-\sqrt N)G_R+\ii(1+\sqrt N)F_R\cos\theta\big]\e^{\ii\phi},
\end{align}
\begin{align}
 (\nabla_\phi q_R)_1
 &=\frac{\ii Q}{2}\sin\theta
   \big[(1+\sqrt N)F_R+\ii(1-\sqrt N)G_R\cos\theta\big]\e^{-\ii\phi},\\
 (\nabla_\phi q_R)_2
 &=-\frac{Q}{2}(1-\sqrt N)G_R\sin^2\theta,\\
 (\nabla_\phi q_R)_3
 &=-\frac{Q}{2}(1-\sqrt N)G_R\sin^2\theta,\\
 (\nabla_\phi q_R)_4
 &=\frac{\ii Q}{2}\sin\theta
   \big[(1+\sqrt N)F_R-\ii(1-\sqrt N)G_R\cos\theta\big]\e^{\ii\phi}.
\end{align}

The angular derivatives of the left-handed field are
\begin{align}
 (\mathcal D_\theta q_L)_1
 &=-\frac{Q}{2}
   \Big\{(f_A-\sqrt N)G_L-f_BF_L
       +\ii\big[(f_A+\sqrt N)F_L+f_BG_L\big]\cos\theta\Big\}\e^{-\ii\phi},\\
 (\mathcal D_\theta q_L)_2
 &=-\frac{\ii Q}{2}\big[(f_A+\sqrt N)F_L+f_BG_L\big]\sin\theta,\\
 (\mathcal D_\theta q_L)_3
 &=-\frac{\ii Q}{2}\big[(f_A+\sqrt N)F_L+f_BG_L\big]\sin\theta,\\
 (\mathcal D_\theta q_L)_4
 &=\frac{Q}{2}
   \Big\{-(f_A-\sqrt N)G_L+f_BF_L
       +\ii\big[(f_A+\sqrt N)F_L+f_BG_L\big]\cos\theta\Big\}\e^{\ii\phi},
\end{align}
\begin{align}
 (\mathcal D_\phi q_L)_1
 &=-\frac{Q}{2}\sin\theta
   \Big\{(f_A+\sqrt N)F_L+f_BG_L
       -\ii\big[(f_A-\sqrt N)G_L-f_BF_L\big]\cos\theta\Big\}\e^{-\ii\phi},\\
 (\mathcal D_\phi q_L)_2
 &=\frac{\ii Q}{2}\big[(f_A-\sqrt N)G_L-f_BF_L\big]\sin^2\theta,\\
 (\mathcal D_\phi q_L)_3
 &=\frac{\ii Q}{2}\big[(f_A-\sqrt N)G_L-f_BF_L\big]\sin^2\theta,\\
 (\mathcal D_\phi q_L)_4
 &=\frac{Q}{2}\sin\theta
   \Big\{-(f_A+\sqrt N)F_L-f_BG_L
       -\ii\big[(f_A-\sqrt N)G_L-f_BF_L\big]\cos\theta\Big\}\e^{\ii\phi}.
\end{align}

The Higgs doublet and its covariant derivatives are
\begin{align}
\Phi_1&=\frac{\ii v}{\sqrt2}K\sin\theta\,\e^{-\ii\phi},\\
\Phi_2&=\frac{v}{\sqrt2}(H-\ii K\cos\theta),\\
(D_t\Phi)_1&=0,\\
(D_t\Phi)_2&=0,\\
(D_r\Phi)_1
 &=\frac{\ii vM_W}{\sqrt2}K'\sin\theta\,\e^{-\ii\phi},\\
(D_r\Phi)_2
 &=\frac{vM_W}{\sqrt2}(H'-\ii K'\cos\theta),\\
(D_\theta\Phi)_1
 &=\frac{v}{2\sqrt2}
   \Big[(1-f_A)H-f_BK
       +\ii\big((1+f_A)K-f_BH\big)\cos\theta\Big]\e^{-\ii\phi},\\
(D_\theta\Phi)_2
 &=\frac{\ii v}{2\sqrt2}
   \big[(1+f_A)K-f_BH\big]\sin\theta,\\
(D_\phi\Phi)_1
 &=\frac{v\sin\theta}{2\sqrt2}
   \Big[(1+f_A)K-f_BH
       -\ii\big((1-f_A)H-f_BK\big)\cos\theta\Big]\e^{-\ii\phi},\\
(D_\phi\Phi)_2
 &=-\frac{\ii v}{2\sqrt2}
   \big[(1-f_A)H-f_BK\big]\sin^2\theta.
\end{align}

\end{document}